\documentclass[11pt,twoside,a4paper,cmspaper,final,collab]{cms-tdr}
\def\svnVersion{66904db}\def\svnDate{2026/12/10}\def\cmsCernNoTag{CERN-EP-2026-271}\def\cmsCernDate{\today}\def\cmsMessage{Submitted to Physical Review D}
\begin{document}\cmsNoteHeader{EXO-24-019}

\newcommand{\eejj}{\ensuremath{\Pe\Pe\text{jj}}\xspace}
\newcommand{\mee}{\ensuremath{m_{\Pe\Pe}}\xspace}
\newcommand{\meejj}{\ensuremath{m_{\Pe\Pe\text{j}\text{j}}}\xspace}
\newcommand{\st}{\ensuremath{S_{\mathrm{T}}}\xspace}
\newcommand{\mejmin}{\ensuremath{m_{\Pe\text{j}}^\text{min}}\xspace}
\newcommand{\mejIndiv}[2]{\ensuremath{m_{\Pe#1\text{j#2}}}\xspace}
\newcommand{\mejmax}{\ensuremath{m_{\Pe\text{j}}^\text{max}}\xspace}
\newcommand{\zjets}{\ensuremath{\PZ/\PGgst\text{+jets}}\xspace}
\newcommand{\wjets}{\ensuremath{\PW\text{+jets}}\xspace}
\newcommand{\mlq}{\ensuremath{m_{\text{LQ}}}\xspace}
\newcommand{\gammajets}{\ensuremath{\PGg\text{+jets}}\xspace}
\providecommand{\cmsTable}[1]{\resizebox{\textwidth}{!}{#1}}

\cmsNoteHeader{EXO-24-019}
\title{Search for pair production of leptoquarks decaying to electrons and quarks in proton-proton collisions at \texorpdfstring{$\sqrt{s}=13\TeV$}{sqrt(s) = 13 TeV}}

\date{\today}

\abstract{
  A search for the pair production of leptoquarks (LQs) decaying to electrons and jets is performed using proton-proton collision data recorded at a center-of-mass energy of 13\TeV with the CMS detector at the LHC. The data correspond to an integrated luminosity of 138\fbinv and were collected from 2016 to 2018. The LQs are assumed to decay promptly to a quark and an electron with a branching fraction $\beta$. The search targets a final state with two electrons and two jets. No excess of data over the background expectation is observed. Scalar LQs with $\beta=1$ are (expected to be) excluded at 95\% confidence level for masses below 1710 (1760)\GeV.  The data are also interpreted to set exclusion limits on vector LQs considering the minimal and the Yang--Mills coupling scenarios. Vector LQs are (expected to be) excluded at 95\% confidence level for $\beta=1$ below masses of 2110 (2170)\GeV and below 2530 (2530)\GeV for the minimal and Yang--Mills coupling scenarios, respectively.

}

\hypersetup{
pdfauthor={CMS Collaboration},
pdftitle={Search for pair production of leptoquarks decaying to electrons and quarks in proton-proton collisions at sqrt(s) = 13 TeV},
pdfsubject={CMS},
pdfkeywords={CMS, leptoquark, electron, quark}}

\maketitle 

\section{Introduction}
\label{sec:introduction}

The standard model (SM) of particle physics describes particle properties and their interactions with remarkable accuracy, yet it leaves several fundamental questions unanswered.
Among these, the observed similarity between the lepton and quark families does not have an obvious explanation.
Leptoquarks (LQs) are hypothetical heavy particles with electric and color charges that can provide an explanation for this similarity.
The LQs arise in several theoretical extensions of the SM,
including grand unified theories with symmetry groups ${\mathcal SU}(4)$~\cite{gut0,gut1}, ${\mathcal SU}(5)$, ${\mathcal SO}(10)$, and ${\mathcal SU}(15)$~\cite{gut2,gut3,gut4,gut5,gut6,gut7};
technicolor~\cite{technicolor1,technicolor2,technicolor3}; superstring-inspired models~\cite{superstring_e6};
and models with quark and lepton compositeness~\cite{composite}.
In these models, LQs can be scalar or vector bosons, are color triplets under ${\mathcal SU}(3)_\mathrm{C}$, have fractional electric charge, and carry both lepton and baryon quantum numbers.
To avoid large flavor-changing neutral currents and lepton flavor violation, coupling of leptons and quarks to only a single lepton-quark generation was traditionally imposed, which led to the nomenclature of first-, second-, and third-generation LQs~\cite{mBRW,KUZE20031}.
Renewed theoretical interest in LQs~\cite{Dorsner:2016wpm,Diaz:2017lit,Buttazzo:2017ixm,Calibbi:2017qbu,Hiller:2018wbv} across different lepton-quark generations has arisen as a possible explanation of the persistent tension between measurements of the $R(\PD)$ and $R(\PDst)$ ratios and their SM predictions~\cite{BaBar:2012obs,BaBar:2013mob,Belle:2015qfa,Belle:2016dyj,Belle:2017ilt,Belle:2019rba,belle:2025,LHCb:2015gmp,LHCb:2017smo,LHCb:2017rln,LHCb:2017vlu,LHCb:2023cjr,LHCb:2023zxo}.
Supersymmetric models with $R$-parity violation also predict particles with LQ-like decay modes~\cite{Barbier:2004ez}.

\begin{figure*}[hbt]
   \centering
   {\includegraphics[width=.23\textwidth]{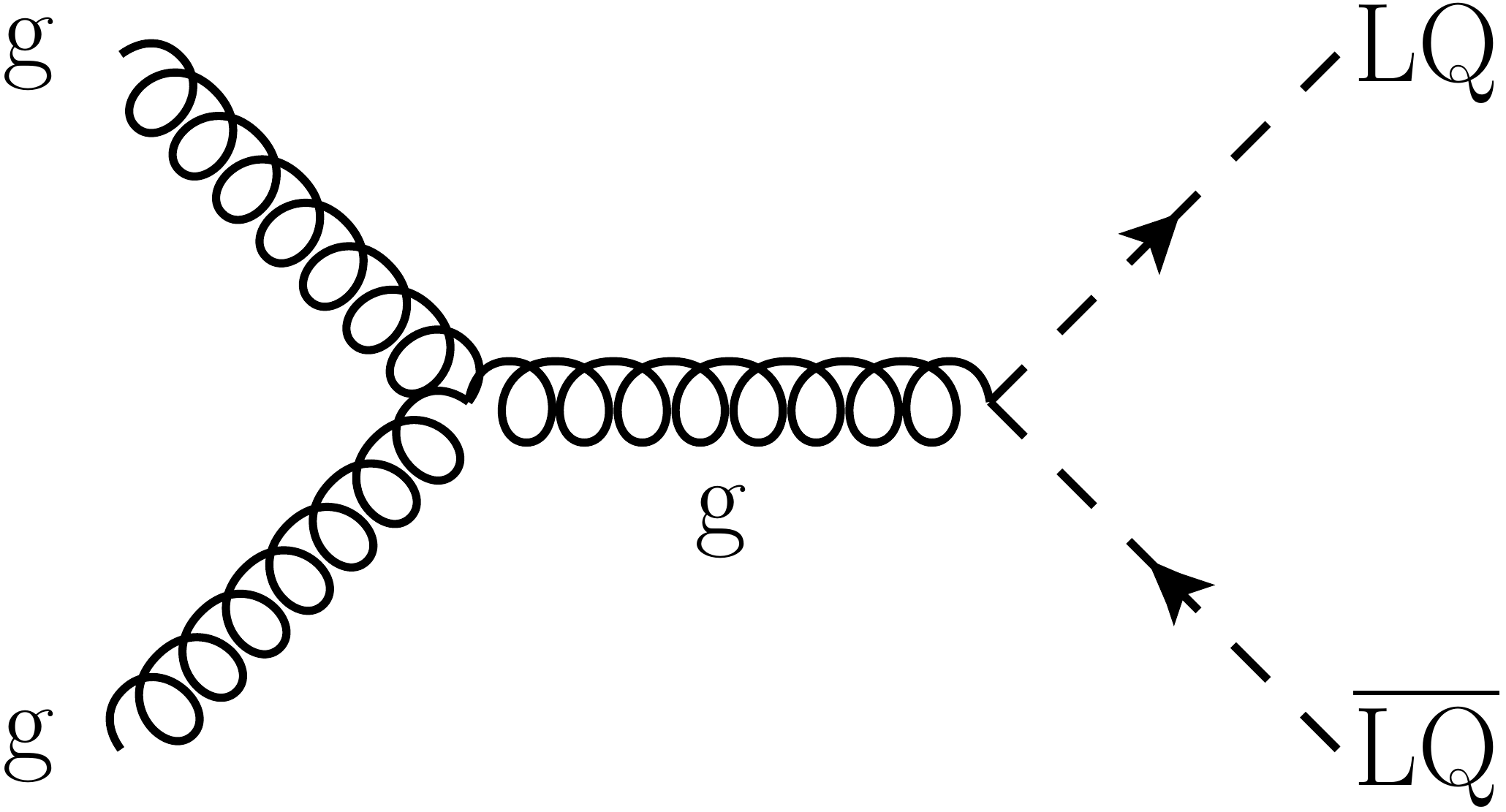}}\hspace*{0.2cm}
   {\includegraphics[width=.23\textwidth]{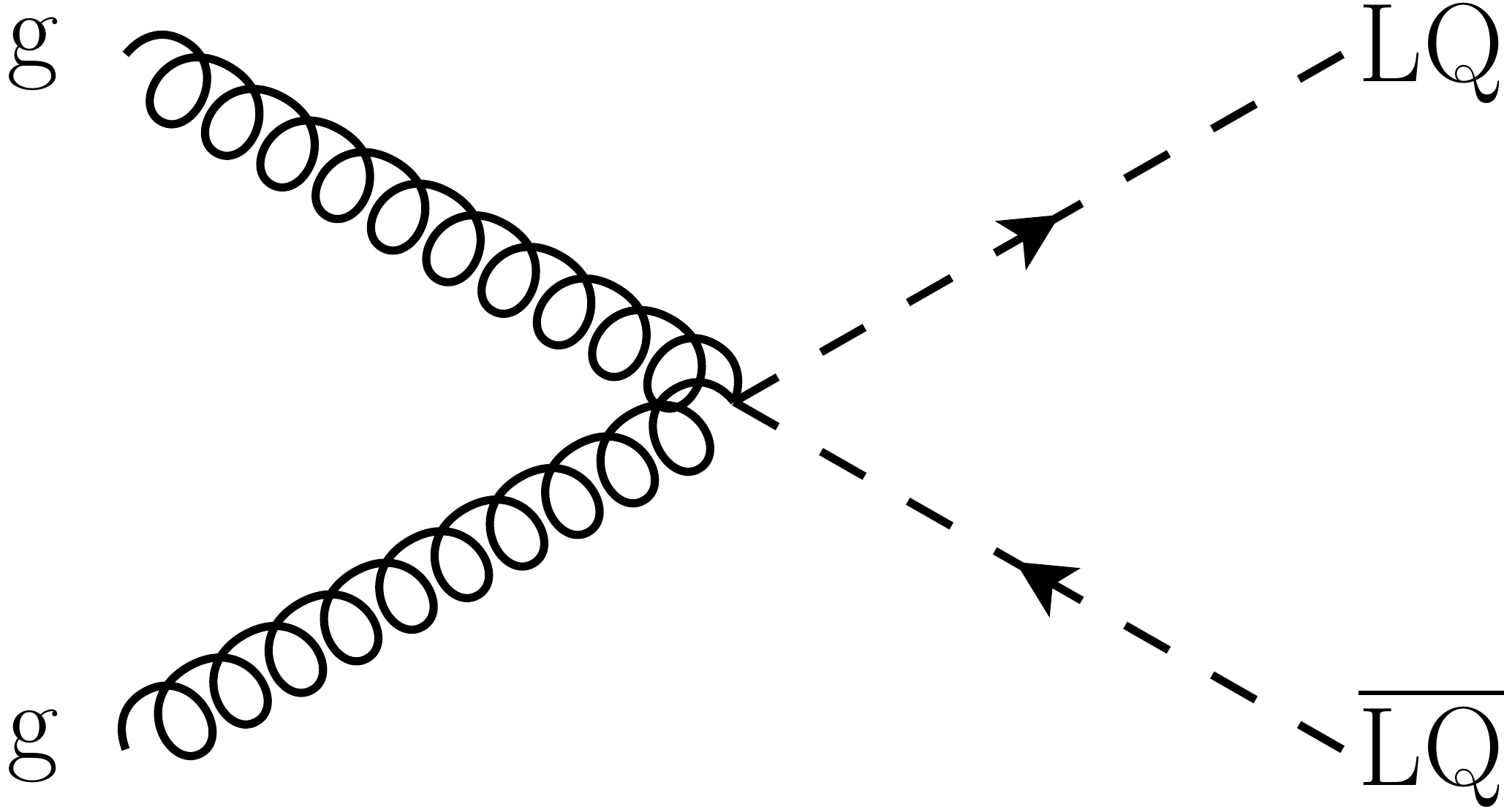}}\hspace*{0.2cm}
   {\includegraphics[width=.23\textwidth]{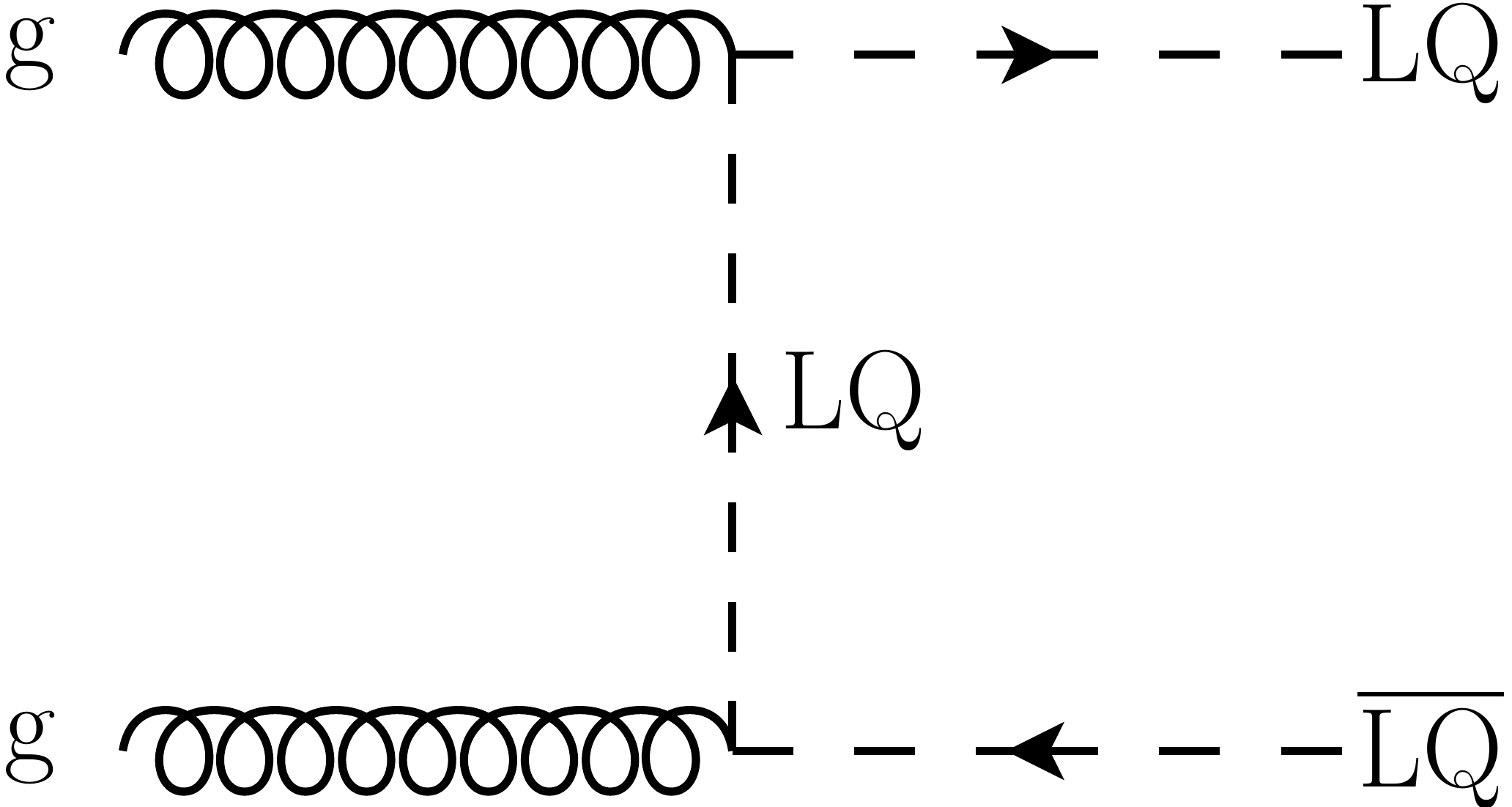}}\hspace*{0.2cm}
   {\includegraphics[width=.23\textwidth]{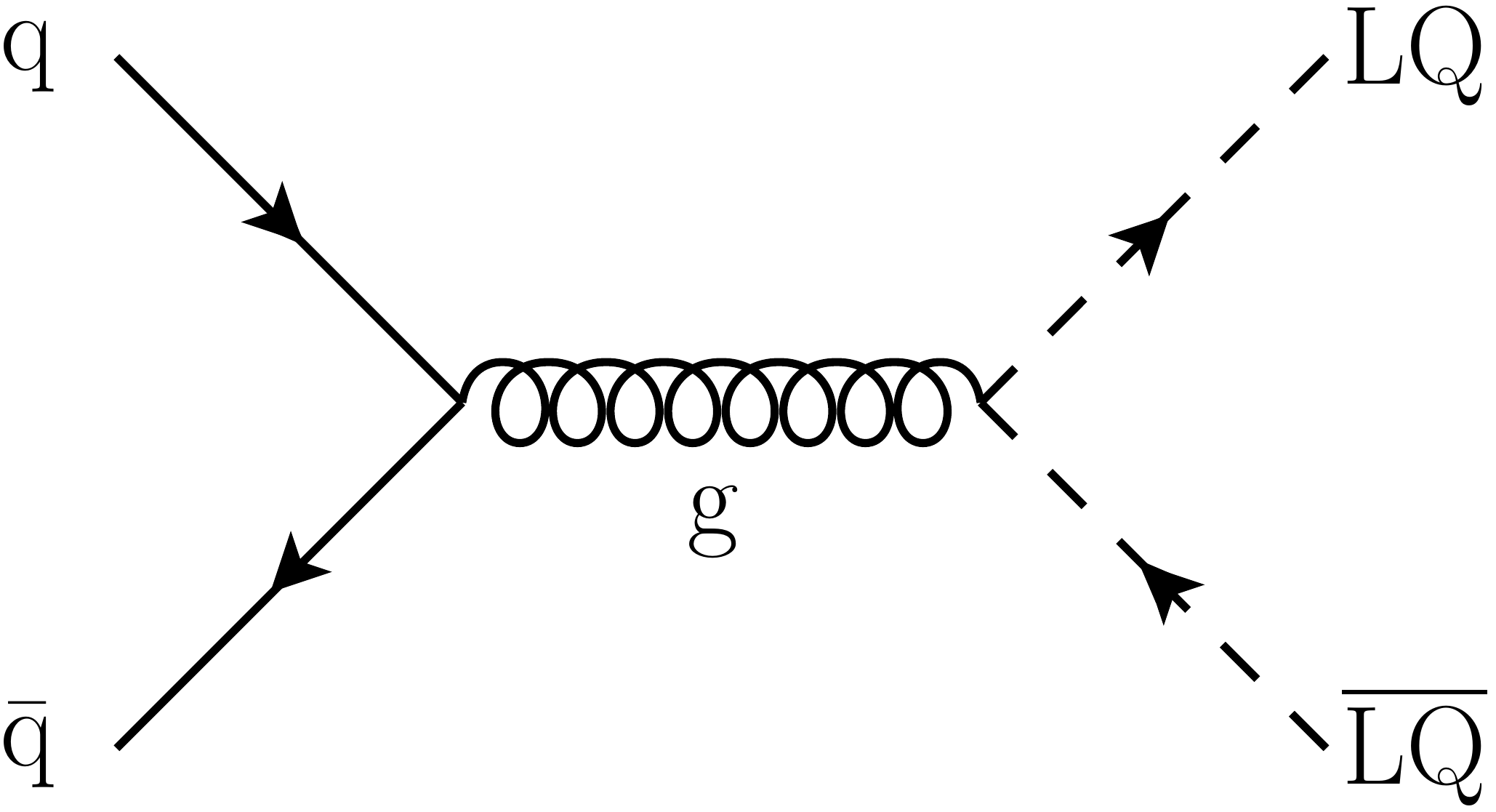}}
   \caption{Leading-order Feynman diagrams for the LQ pair production channels at the LHC.}
   \label{fig:lqDiagrams}
\end{figure*}

Scalar LQ interactions with SM particles are determined by three parameters: the LQ mass \mlq; the LQ branching fraction to a charged lepton and a quark, $\beta$; and the LQ-lepton-quark Yukawa coupling, $\lambda$~\cite{mBRW}.
At the CERN LHC, LQs can be produced in pairs and singly.
The pair production cross section is nearly independent of $\lambda$ and dominates over single production for moderate values of $\lambda$ at LHC energies~\cite{Diaz:2017lit,Buonocore:2020erb}.
Gluon-gluon fusion is the main process for pair production, with quark-antiquark annihilation providing an additional significant contribution.
The leading-order (LO) pair production processes at the LHC are shown in Fig.~\ref{fig:lqDiagrams}.

In addition to scalar LQs, we consider vector LQs in the U$_\mathrm{1}$ model~\cite{lqToolbox}, an ${\mathcal SU}(2)_\mathrm{L}$ singlet with a hypercharge 2/3, in which the LQ couples only to left-handed fermions. 
Vector LQs have an additional, anomalous coupling parameter $\kappa$ to describe their interactions with the gluon field~\cite{Blumlein}, and we consider here the cases $\kappa=0$ (the minimal coupling scenario) and $\kappa=1$ (the Yang--Mills type coupling) using the convention in Ref.~\cite{Diaz:2017lit}. 

Previous experiments at the CERN LEP~\cite{OPAL:2003jow}, DESY HERA~\cite{Chekanov:2003af,H1Collaboration:2011qaa}, and Fermilab Tevatron~\cite{Acosta:2005ge,Abazov:2009ab} colliders searched for LQ production and excluded at 95\% confidence level (\CL) the existence of LQs with masses below several hundred\GeV .
At the LHC, the CMS experiment extended the limits on pair production of LQs decaying into an electron or a neutrino, and a jet using proton-proton ($\Pp\Pp$) collision data recorded at center-of-mass energies of
7\TeV~\cite{CMS:2010chx,CMS:2011zfm,CMS:2012iln},
8\TeV~\cite{CMS:2015gua}, 
and 13\TeV~\cite{CMS:2018ncu}.
The LQ searches by CMS are organized by lepton flavor, with other publications providing results utilizing final states with muons and tau leptons.  
The CMS Collaboration also searched for $t$-channel exchange of LQs in the dielectron and dimuon spectra, setting limits on the LQ-lepton-quark coupling for scalar and vector LQs with \mlq\ of 1--5~\TeV~\cite{CMS:2025iix}.

The ATLAS experiment also searched for pair-produced LQs decaying to electrons and quarks \cite{ATLAS:2011atv,ATLAS:2011zhi,ATLAS:2015hsi,ATLAS:2016wab,ATLAS:2019ebv,ATLAS:2020dsk}, and set
a lower limit on the \mlq\ of 1.8\TeV for $\beta = 1$ using the 2015--2018 dataset at $\sqrt{s} = 13$\TeV and assuming the top squark pair-production cross section in lieu of that of LQs~\cite{ATLAS:2020dsk}.
Another search from ATLAS set limits on resonant production of scalar LQs decaying to electrons and light quarks for \mlq\ of up to 3.4\TeV for $\lambda = 1$ and up to 3.1\TeV for decays to electrons and \PQb quarks for $\lambda = 3.5$~\cite{ATLAS:2025upm}.

We search for pair production of LQs, where each LQ is assumed to decay promptly to an electron and a quark, the latter being reconstructed as a hadronic jet.
Therefore, we select events containing two high transverse momentum (\pt) electrons and two high-\pt\ jets, denoted as {\eejj}.
This final state provides a higher product of signal acceptance and efficiency, as well as lower background contributions, than final states containing neutrinos~\cite{CMS:2025iix}, and provides sensitivity to a wide range of values of $\beta$.
Since we do not apply a specific quark flavor selection on the jets, the results of this search are valid for LQ decays to an electron and any quark flavor, except for the top quark.
This search is based on the 2016--2018 dataset at $\sqrt{s} = 13$\TeV, corresponding to an integrated luminosity of 138 fb$^{-1}$, and uses an improved multivariate analysis technique compared to an earlier search~\cite{CMS:2018ncu}.

While lepton-induced~\cite{Buonocore:2020erb} and gluon-induced single LQ production, the t-channel LQ exchange process, and $\lambda$-dependent corrections to pair production can become important for large Yukawa couplings, they are expected to be small for the range of $\lambda$ considered in this search~\cite{Diaz:2017lit,Buonocore:2020erb}.
Tabulated results are provided in the HEPData record for this analysis~\cite{hepdata}.

\section{The CMS detector}
\label{sec:detector}

The central feature of the CMS apparatus is a superconducting solenoid of 6\unit{m} internal diameter, providing a magnetic field of 3.8\unit{T}. Within the solenoid volume are a silicon pixel~\cite{Phase1Pixel} and strip tracker, a lead tungstate crystal electromagnetic calorimeter (ECAL), and a brass and scintillator hadron calorimeter (HCAL), each composed of a barrel and two endcap sections. Forward calorimeters extend the pseudorapidity ($\eta$) coverage provided by the barrel and endcap detectors.
Muons are reconstructed in gas-ionization detectors embedded in the steel flux-return yoke outside the solenoid. More detailed descriptions of the CMS detector, together with a definition of the coordinate system used and the relevant kinematic variables, can be found in Refs.~\cite{CMS:2008xjf, CMS:2023gfb}.
Events of interest are selected using a two-tiered trigger system. The first level (L1), composed of custom hardware processors, uses information from the calorimeters and muon detectors to select events at a rate of around 100\unit{kHz} within a fixed latency of 4\mus~\cite{CMS:2020cmk}. The second level, known as the high-level trigger, consists of a farm of processors running a version of the full event reconstruction software optimized for fast processing, and reduces the event rate to a few kHz before data storage~\cite{CMS:2016ngn,CMS:2024aqx}.

\section{Data and simulated samples}
\label{sec:samples}
Data analyzed in the search were acquired by the CMS detector in  2016--2018 {$\Pp\Pp$} collisions at $\sqrt{s} = 13$\TeV, and correspond to an integrated luminosity of 138\fbinv~\cite{LUM-17-003, LUM-20-001-arxiv}.
Electron and photon candidates are reconstructed from energy deposits forming clusters in the ECAL.
In the case of electron candidates, the clusters are matched to charged-particle tracks within $\abs{\eta} <$~2.5.
Then, track and calorimetric isolation as well as cluster shape requirements are imposed~\cite{CMS:2020uim}.
Events are selected using a combination of triggers requiring either a single isolated electron candidate or a single photon candidate~\cite{CMS:2016ngn}, in order to improve the signal efficiency at higher \pt ranges.
These triggers impose different minimum \pt thresholds in different data-taking years.
Selected electron candidates must have a minimum \pt of 27\GeV in 2016, 35\GeV in 2017, and 32\GeV in 2018.
Candidates passing photon triggers, in contrast, must have a minimum \pt of 175\GeV (2016) or 200\GeV (2017--2018), and are not required to pass track matching, isolation, or cluster shape requirements that are imposed in electron triggers.

Scalar LQ signal samples are generated using the triplet scalar S3 model of Ref.~\cite{Dorsner:2016wpm} and produced for  \mlq\ values ranging from 300--3000\GeV in 100\GeV steps.
The generation is performed at LO with {\MGvATNLO}~\cite{amcnlo,MadGraph} version 2.6.5 and the NNPDF3.1LO parton distribution function (PDF) set~\cite{nnpdf}.
The LQs are forced to decay to electrons and \PQd\ quarks: $\text{LQ}\to\Pem\PQd$ and  $\overline{\text{LQ}}\to\Pep\PAQd$, \ie, $\beta =$~1.
This results in an $\Pep\Pem\PQd\PAQd$ final state.
In addition,
we use different signal samples, generated in the same way, where the LQ decays to an electron and a \PQb\ quark instead of a \PQd\ quark. 

Scalar LQ production cross sections are calculated using {\MGvATNLO} version 2.7.2 and the LQ toolbox~\cite{lqToolbox} at next-to-LO (NLO) in perturbative quantum chromodynamics (QCD)~\cite{lqToolbox, kramer, mandal}, neglecting contributions that depend on the LQ-lepton-quark Yukawa coupling $\lambda$, with the \textsc{PDF4LHC15}~\cite{pdf4lhc} PDF set.

The vector LQ production cross sections are calculated using the NNPDF3.1LO PDF set~\cite{nnpdf} at LO.
The scalar LQ signal samples are used for the signal acceptance and efficiency calculations in the vector interpretation as well, since the kinematics of the vector LQ decay are similar to those for the scalar LQ in the most relevant \mlq\ range.
This approach is inspired by Ref.~\cite{Diaz:2017lit}, which found a difference of less than 10\% in the product of acceptance and efficiency, as well as by earlier CMS LQ searches.

Considering the \eejj\ final state, the main SM background comes from \zjets\ and {\ttbar}+jets production.
Secondary backgrounds include diboson ($\PW\PW$/$\PW\PZ$/$\PZ\PZ$)+jets, single top quark production, and QCD multijet production.
The QCD multijet process, along with small contributions from \wjets\ and \gammajets\ processes, arise as backgrounds when one or more jets are misidentified as electrons,
and are estimated using a method based on control samples in data as described in Section~\ref{sec:background}.
The \zjets\ samples are generated at NLO using \MGvATNLO\ with the \textsc{FxFx} merging scheme~\cite{Frederix:2012ps}, and have an electroweak NLO correction applied, as a function of \PZ boson \pt, taken from theoretical calculations described in Refs.~\cite{Kallweit:2014xda,Kallweit:2015fta,Kallweit:2015dum,Lindert:2017olm}.
For training the boost decision tree (BDT) only, alternative \zjets\ samples generated with {\MGvATNLO} at LO using the MLM merging scheme~\cite{Alwall_2007} are used.
Diboson, single top quark, and {\ttbar}+jets samples are generated at NLO using \MGvATNLO\ or \POWHEG\ v2~\cite{Frixione:2007vw,powheg,Alioli:2009je,Alioli:2010xd,Melia:2011tj,Nason:2013ydw,Frixione:2007nw}.
The background samples are generated with the NNPDF3.1 PDF set at next-to-NLO.

For all samples, parton showering and hadronization are simulated with \PYTHIA\ 8.240~\cite{pythia8p2}.
The CMS detector response and acceptance are simulated with the \GEANTfour\ software package~\cite{Geant1,Geant2}.
The underlying-event tune used for background samples is CP5, while CP2 is used for LQ signal samples to be consistent with the PDF used~\cite{cp5}.
Additional pp collisions in the same or neighboring bunch crossings (pileup) are simulated by generating minimum bias events in \PYTHIA\ following the multiplicity of these interactions observed in data and layering them on top of the hard scattering interaction.
The energy scales and resolutions of the electrons and jets, along with the trigger efficiency of the electrons, are corrected in the simulated samples such that they match those measured in the data~\cite{CMS:2020uim,CMS:2016lmd}.

\section{Event reconstruction}
\label{sec:reconstruction}

The global event reconstruction, also called particle-flow (PF) event reconstruction~\cite{CMS:2017yfk}, aims to reconstruct and identify each individual particle in an event, with an optimized combination of all subdetector information.
In this process, the identification of the particle type (photon, electron, muon, charged hadron, neutral hadron) plays an important role in the determination of the particle direction and energy.
Photons are identified as ECAL energy clusters not linked to the extrapolation of any charged-particle trajectory to the ECAL.
Electrons are identified as a primary charged-particle track and potentially many ECAL energy clusters corresponding to this track extrapolation to the ECAL and to possible bremsstrahlung photons emitted along the way through the tracker material.
Muons are identified as charged-particle tracks in the silicon tracker consistent with either a track or several hits in the muon system, and associated with calorimeter deposits compatible with the muon hypothesis.
Charged hadrons are identified as charged-particle tracks that are not identified as electrons or muons.
Finally, neutral hadrons are identified either as HCAL energy clusters not linked to any charged-hadron trajectory, or as a combined ECAL and HCAL energy excess with respect to the expected charged-hadron energy deposit.

The energy of photons is obtained from the ECAL measurement.
The energy of electrons is determined from a combination of the track momentum at the primary $\Pp\Pp$ interaction vertex (PV), the corresponding ECAL cluster energy, and the energy sum of all bremsstrahlung photons attached to the track, whose energy is measured in the ECAL.
The PV is taken to be the vertex corresponding to the hardest scattering in the event, evaluated using tracking information alone, as described in Section 9.4.1 of Ref.~\cite{CMS-TDR-15-02}.
The energy of muons is obtained from the corresponding track momentum.
The energy of charged hadrons is determined from a combination of the track momentum and the corresponding ECAL and HCAL energies, corrected for the response function of the calorimeters to hadronic showers. Finally, the energy of neutral hadrons is obtained from the corresponding corrected ECAL and HCAL energies. 

For each event, hadronic jets are clustered from these reconstructed particles using the infrared- and collinear-safe anti-\kt algorithm~\cite{Cacciari:2008gp, Cacciari:2011ma} with a distance parameter of 0.4. Jet momentum is determined as the vectorial sum of all particle momenta in the jet, and is found from simulation to be, on average, within 5-10\% of the true momentum over the entire \pt spectrum and detector acceptance. Pileup interactions can contribute additional tracks and calorimetric energy depositions to the jet momentum. To mitigate this effect, charged particles identified to be originating from pileup vertices are discarded and an offset correction is applied to correct for remaining contributions. Jet energy corrections are derived from simulation to bring the measured response of jets to that of particle-level jets on average. Measurements in data of the momentum balance in dijet, \PGg{}+jet, \PZ{}+jet, and multijet events are used to account for any residual differences in the jet energy scale between data and simulation~\cite{CMS:2016lmd}. The jet energy resolution amounts typically to 15--20\% at 30\GeV, 10\% at 100\GeV, and 5\% at 1\TeV~\cite{CMS:2016lmd}.
Additional selection criteria are applied to each jet to remove jets potentially dominated by anomalous contributions from various subdetector components or reconstruction failures~\cite{CMS:2019ctu}.

Jets must have $\pt>50\GeV$ and $\abs{\eta}<2.4$, and only jets separated from
electrons or muons by a cone of radius
$\Delta R=\sqrt{\smash[b]{(\Delta\eta)^2+(\Delta\phi)^2}} \geq 0.3$ are retained.

Electrons are identified by spatially matching a reconstructed
charged-particle track to a cluster of energy deposits in the ECAL.
The ECAL cluster is required to have longitudinal and transverse
profiles compatible with those expected from an electromagnetic shower.
Electrons used in this analysis are required to have
$\pt>50\GeV$ and $\abs{\eta}<2.5$,
excluding the transition regions between barrel and endcap
detectors $1.44<\abs{\eta}<1.57$.
High-energy electron-pair identification~\cite{CMS:2020uim}
are applied to electron candidates in order to reduce backgrounds while maintaining high efficiency for
identification of electrons with large \pt.
The absolute difference in $\eta$ between the ECAL cluster seed and the matched
track is required to be less than 0.004\,(0.006) in the barrel (endcap), and
the corresponding quantity in the azimuthal angle, $\phi$, must be less
than 0.06\unit{rad}. Electrons resulting from the decay of LQs are expected
to be isolated from hadronic activity in the event.  Requirements
are, therefore, applied based on calorimeter energy deposits and tracks
in the vicinity of electron candidates.  The scalar sum of \pt
associated with calorimeter clusters in a cone of radius
$\Delta R=0.3$
centered on the electron candidate, excluding clusters associated
with the candidate itself, must be less than 3\% of the
electron \pt.  A correction to the isolation sum accounts for
contributions from pileup interactions. The track-based isolation, calculated
as the scalar \pt sum of all tracks in the cone defined above, excluding the electron track, must
be less than 5\GeV to reduce misidentification of jets as electrons.
At most one layer of the pixel detector may have missing hits along
the trajectory of the matched track.  The track must also be compatible
with originating from the PV.
To correct for the possible difference of electron reconstruction
and identification efficiencies between data and simulation,
appropriate corrections or scale factors are applied to the simulated
samples.

Muons are reconstructed and identified~\cite{Sirunyan:2018fpa} in order to reject events that contain isolated muons with $\pt>20\GeV$ in order to avoid overlap with LQ searches targeting decays to muons.

The missing transverse momentum (\ptvecmiss) is given by the negative vector
sum of \pt of all reconstructed particles in the event~\cite{CMS:2019ctu}. The magnitude of \ptvecmiss is
referred to as \ptmiss, which is adjusted for jet energy corrections.

\section{Event selection}
\label{sec:selection}

We define several selection stages.
An initial background-dominated selection, referred to as the preselection, is used for the determination of backgrounds in control regions (CRs), as explained in Section~\ref{sec:background}.
An intermediate selection, the BDT training region, is used to train a multivariate classifier for each \mlq\ hypothesis considered in the analysis.
Final selections (or signal regions) are obtained using optimized thresholds on the output of the classifiers, and are used to compare data with SM background expectations to probe for the presence of LQ events.
These final selections, applied on top of the training region, are then used as counting experiments for the statistical analysis.

\begin{figure}[hbtp]
  \centering
    {\includegraphics[width=.39\textwidth]{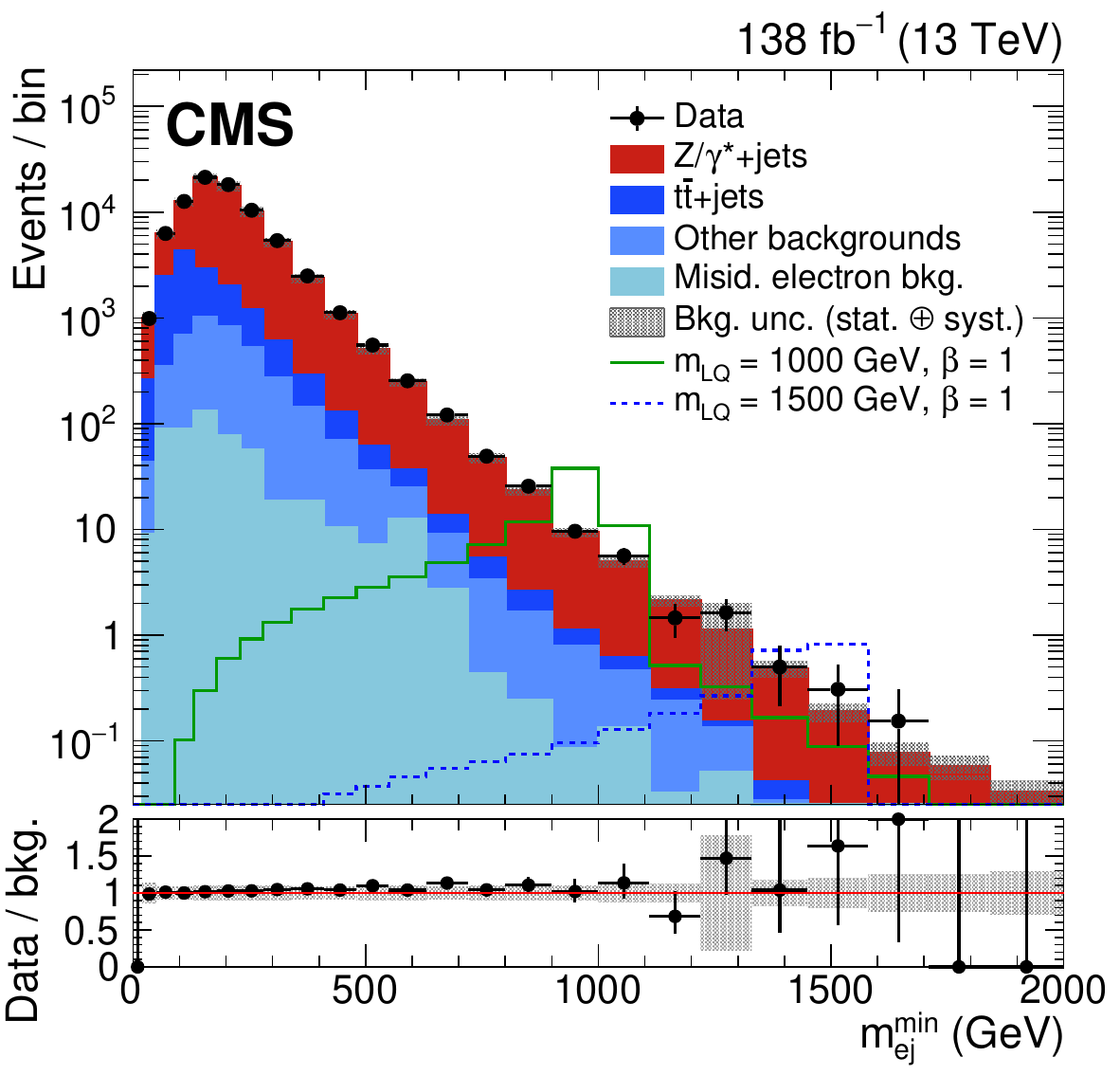}}
    {\includegraphics[width=.39\textwidth]{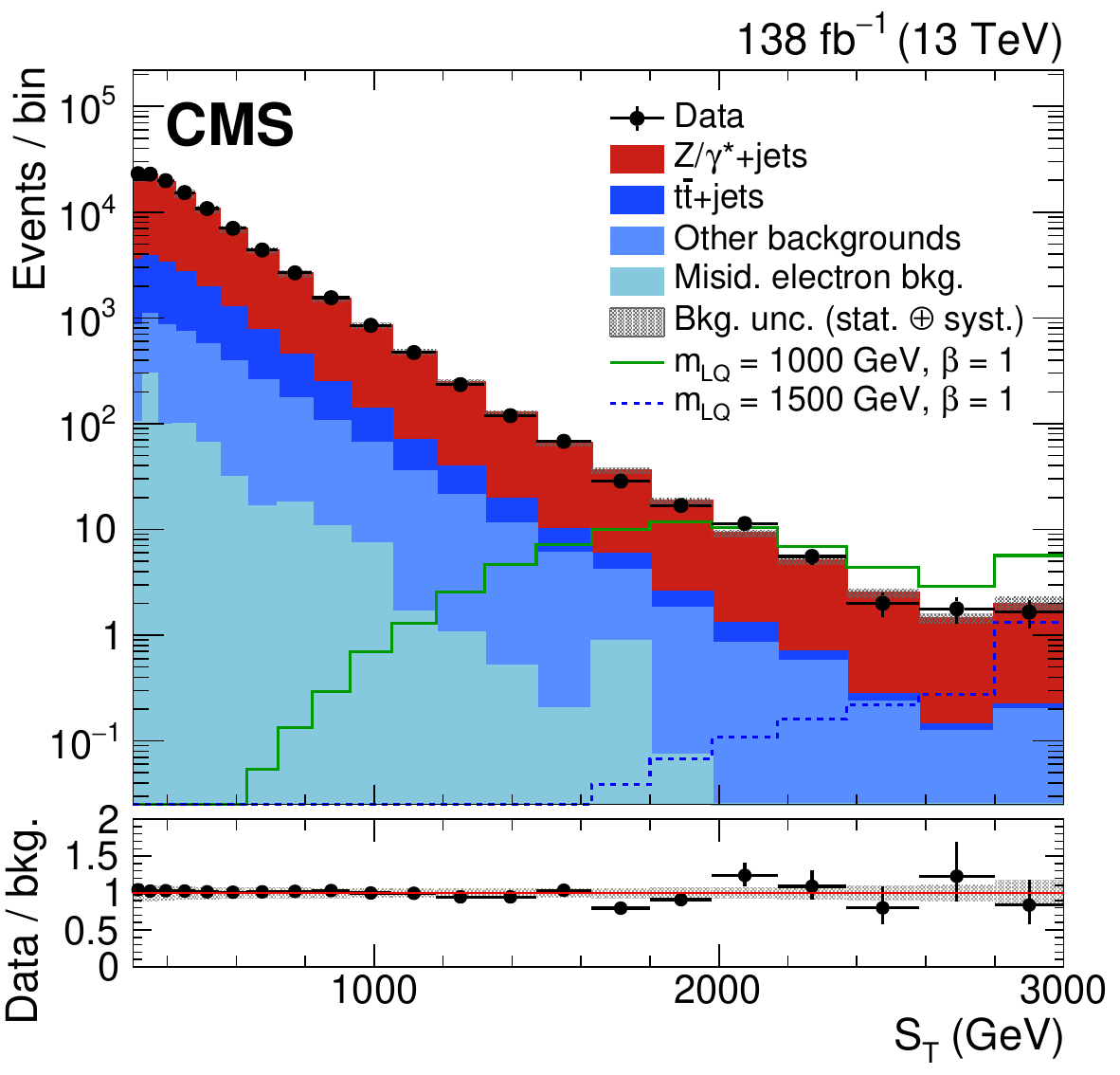}} \\
    {\includegraphics[width=.39\textwidth]{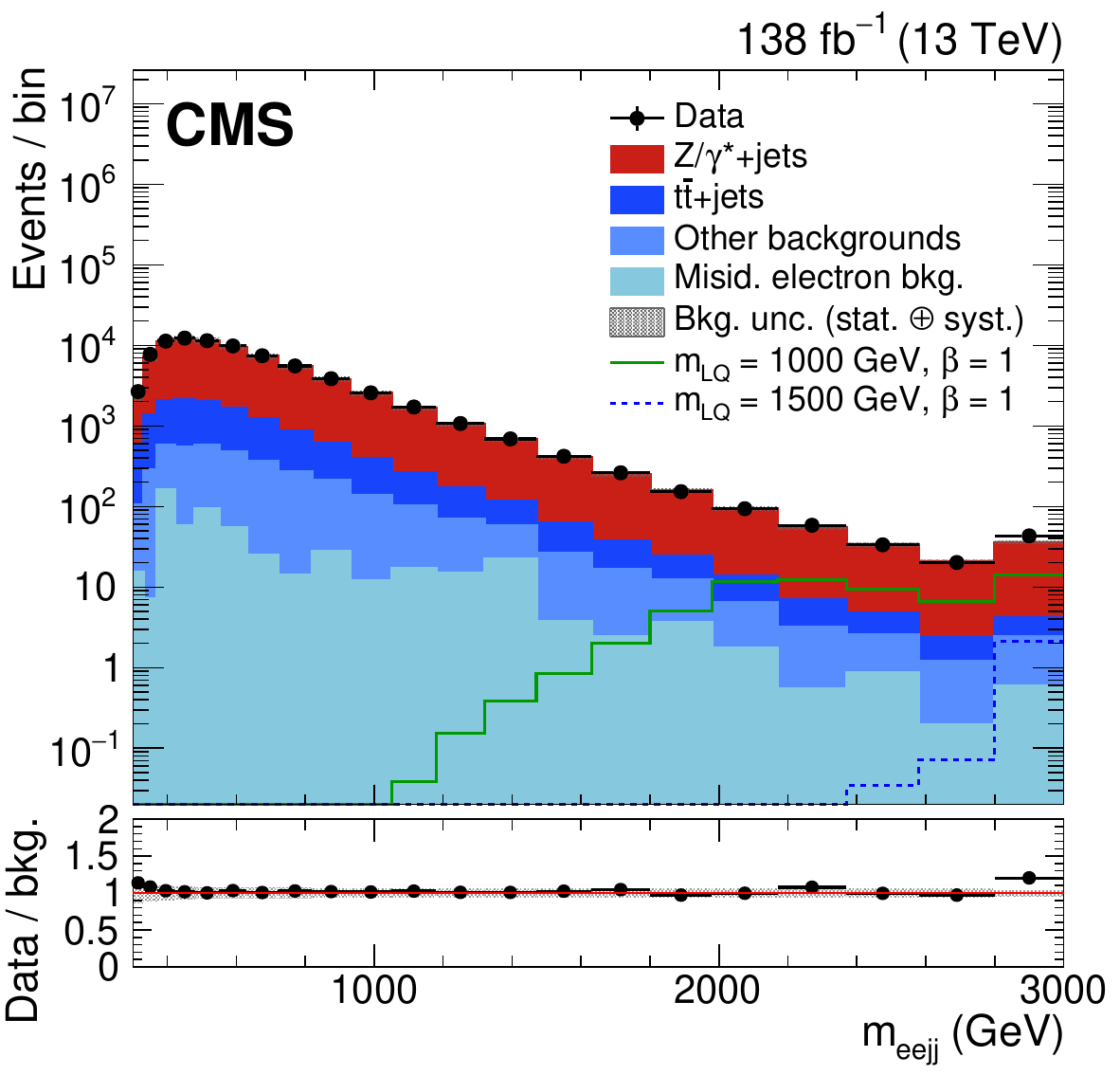}}
    \caption{Data and background comparison for events passing the
      preselection requirements, 
      shown for a subset of variables used in the boosted decision tree training:
      \mejmin, \st, and \meejj.
      ``Other backgrounds'' consist of diboson and single top quark processes.
      ``Misid. electron bkg.'' includes QCD multijet, \wjets, and \gammajets.
      Signal predictions for the scalar \mlq = 1000 and 1500\GeV hypotheses are
      overlaid on the plots.
      The last bins include the overflow events.
      The gray shaded region represents the total (statistical and systematic) background uncertainty.
      The lower panels show the ratio of the data to the expected background.
    }
    \label{fig:preselPlots}
\end{figure}

For the preselection region, we select events with at least two
electrons and at least two jets passing the criteria described
in Section~\ref{sec:reconstruction}.
No opposite-charge requirement is imposed on the electrons, as it would reduce signal efficiency without significantly rejecting background.
When additional objects satisfy these requirements, the
two highest \pt electrons and jets are considered.
Additionally, no muons satisfying the requirements
described in Section~\ref{sec:reconstruction} are permitted.
The dielectron invariant mass \mee is required to be greater than 50\GeV.
The \pt of the dielectron system must be greater than 70\GeV.
The scalar \pt sum over the electrons and two jets,
$\st = \pt(\Pe_1)+\pt(\Pe_2)+\pt(\text j_1)+\pt(\text j_2)$, must be at
least 300\GeV.
We obtain the reconstructed LQ masses, \mejmax and \mejmin,  by pairing the electrons and jets as to minimize the mass difference, where \mejmax is the larger of the two masses.
The four-body mass \meejj is defined using the selected electrons and jets.
Distributions of kinematic variables in data are compared at the preselection level with background estimates and found to agree within uncertainties.
Figure~\ref{fig:preselPlots} shows the distributions of \mejmin, \st, and \meejj.

For the BDT training region, the requirements $\st >400\GeV$, $\mee >220\GeV$, and $\meejj > \mlq$ are added to the analysis preselection.
The BDTs are trained with the gradient boosting algorithm, a minimum node size of 5\% of the total number of training events, and a maximum depth of 3.
Each BDT model comprises 1000 decision trees.
Then, the BDTs are trained on the following 15 variables:
\begin{itemize}
  \item The invariant masses of all possible combinations of the leading two electrons and the leading two jets: \mejIndiv{1}{1}, \mejIndiv{1}{2}, \mejIndiv{2}{1}, \mejIndiv{2}{2};
    \item The invariant masses of the two reconstructed LQ candidates: \mejmin and \mejmax;
    \item \st and the invariant mass \meejj of the two electrons and two highest \pt jets;
    \item \mee of the two electrons; and
    \item \pt of each electron and each of the three highest \pt jets, and the \ptmiss. The third jet is included because we see a slight gain in signal efficiency of the optimized BDT selection for most LQ masses when jet 3 pT is included as a training variable. For events containing exactly two jets, the \pt\ of the third jet is set to 0.
\end{itemize}

The variables shown in Fig.~\ref{fig:preselPlots} are among the most important variables in the BDT training, as they have high separation between signal and background.
The training data for the BDTs are taken from the simulated samples listed in Section~\ref{sec:samples}, except for \zjets, whose samples contain events with negative generator weights.
These negatively weighted events cause technical problems in the training such that the resulting models excessively misclassify background events.
Therefore, the BDT training is done without using negatively weighted events.
Similarly, processes with misidentified electrons are excluded from the training data due to the negatively weighted component involved in the background estimate, as described in Section~\ref{sec:background}.

The BDTs are trained on the LO \zjets\ samples mentioned above and half of each of the {\ttbar}+jets, diboson, single top quark, and LQ signal samples.
Testing is done with the NLO \zjets\ samples described in Section~\ref{sec:samples} and the remaining half of the other datasets.
In both cases, the \zjets\ samples are used with the weight of each event multiplied by 0.5 to preserve the relative yield of the different backgrounds.

For each \mlq, optimal final selection thresholds on the BDT output are obtained by maximizing the approximate median significance~\cite{AsimovSignificance} over a range of BDT outputs and simultaneously requiring a background yield greater than 0.5.
If this produces a BDT output threshold less than zero, we use zero as the threshold instead. 
The optimization uses the testing dataset for LQ signal (with the event weights multiplied by 2 to preserve the ratio of signal to background) and all data from the background samples described in Section~\ref{sec:samples}.

\begin{figure}[hbtp]
  \centering
    {\includegraphics[width=.45\textwidth]{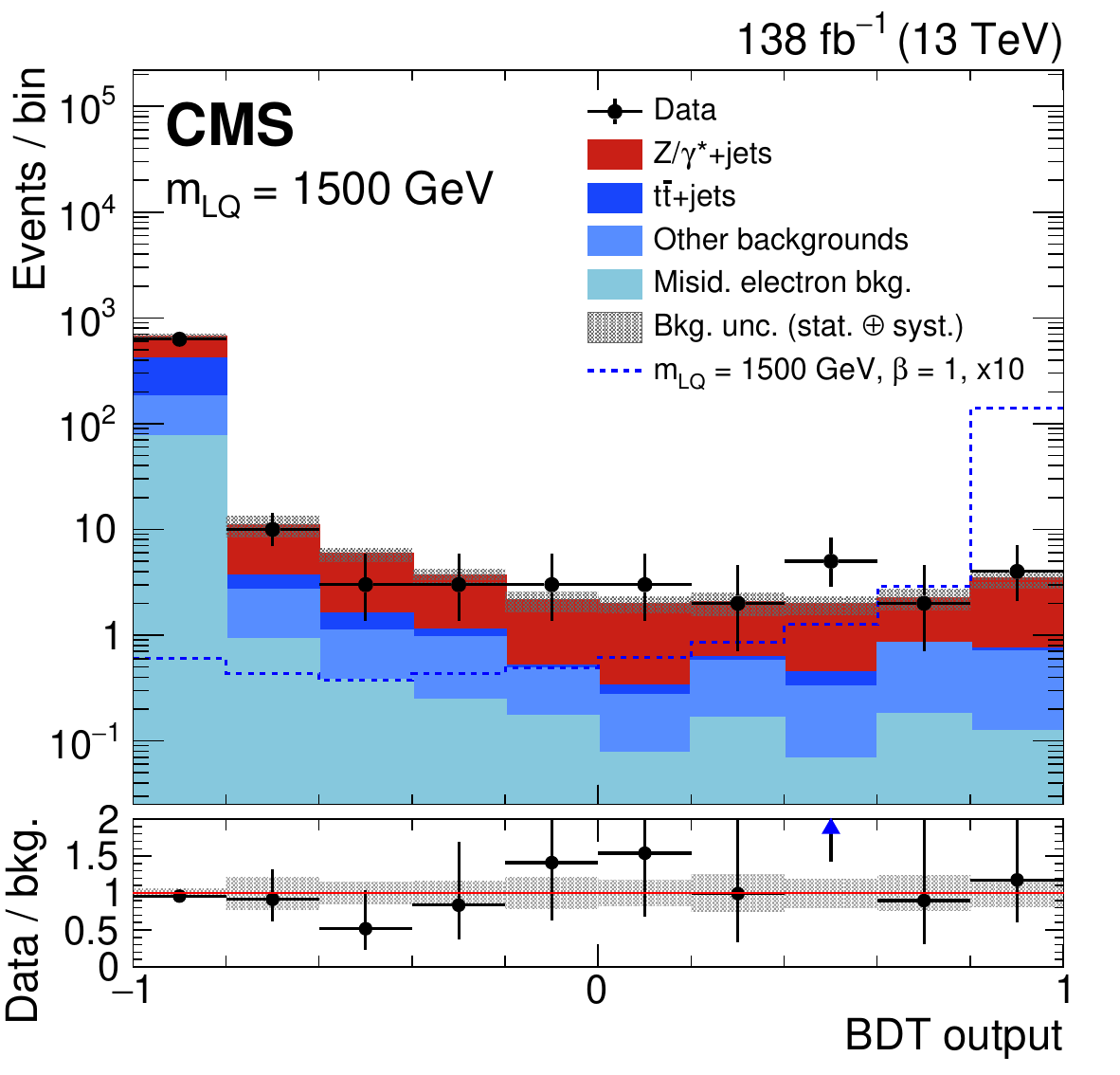}}
    \caption{Data and background comparison in the training region for the output of the BDT model trained with signal mass $\mlq = 1500$\GeV .
      Notations as in Fig.~\ref{fig:preselPlots}.
    }
    \label{fig:BDTOutput}
\end{figure}

\begin{figure}[htbp]
  \centering
  \includegraphics[width=0.48\textwidth]{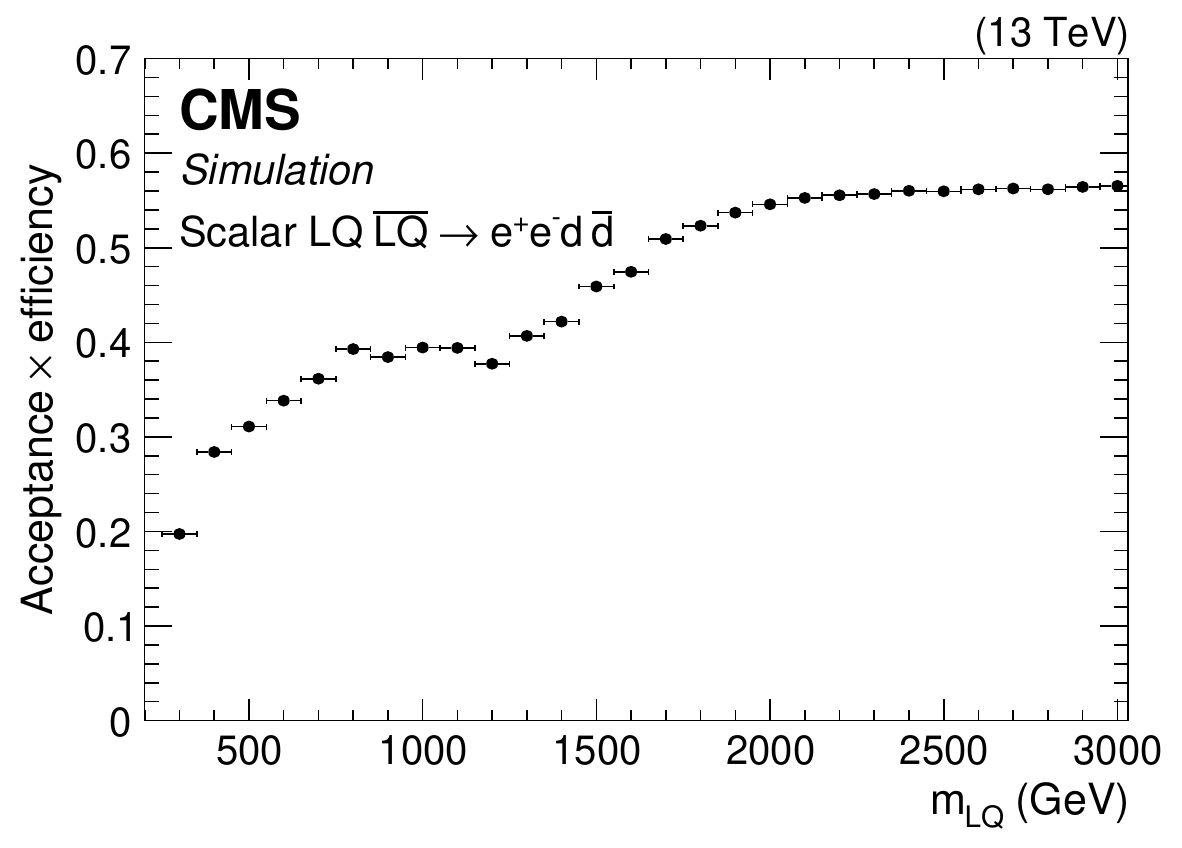}
  \caption{Product of acceptance and efficiency for LQ signals as a function of \mlq after applying the final selections.}
  \label{fig:accTimesEff}
\end{figure}

The distribution of the BDT output in data and simulation in the BDT training region for \mlq = 1500\GeV\ is shown in Fig.~\ref{fig:BDTOutput}. 
The product of the acceptance and efficiency for the LQ signals after applying the \meejj and optimal BDT output selections for each \mlq is shown in Fig.~\ref{fig:accTimesEff}.
The signal efficiency is limited by the requirement to have two electrons passing the electron ID discussed in Section~\ref{sec:reconstruction}.
So, while the BDTs have excellent separation between signal and background and approach 100\% efficiency at high \mlq, the overall signal efficiency of the final event selection plateaus at approximately 55\%.

\section{Background estimation}
\label{sec:background}

The \zjets{} and {\ttbar}+jets backgrounds are estimated from simulation, and normalized to data in two separate CRs which are orthogonal to the BDT training and signal regions.
To be enriched with events from their respective processes, the \zjets{} CR is defined from the preselection with the additional requirement 80~$<$~\mee~$<$~100\GeV, 
while for the {\ttbar}+jets CR the additional requirements are 140~$<$~\mee~$<$~220\GeV and having at least two b-tagged jets.
The \zjets and {\ttbar}+jets CRs have purities of about 95\% and 90\%, respectively, as estimated from simulation.
To apply the b tagging to jets, we use the \textsc{DeepJet} tagger~\cite{deepjet, CMS-DP-2023-005} at the medium working point, and scale factors are applied to account for the differences in efficiencies between simulated samples and data~\cite{CMS:2017wtu}.

Diboson and single top quark processes are estimated directly from simulation.
For single top quark background, when the simulated event counts become scarce, the background yields are fitted to a decaying exponential as a function of the LQ mass.

Multijet and other processes such as \wjets and \gammajets are estimated by using a misidentification rate method based on CRs in data.
The procedure used closely follows those in Refs.~\cite{CMS:2018ncu,ZPrime2015} and is summarized here.
For this calculation, a ``loose'' electron identification (ID) is defined by relaxing the requirements for the calorimeter shower profile and track-cluster matching.
Events are selected using single-photon triggers with lower \pt\ thresholds than those used for the main analysis.
First, a CR of loose electron events is used to calculate the probability that a jet which passes the loose electron ID will also pass the nominal electron ID. 
The number of loose electrons passing the nominal electron ID will contain contributions both from electrons and from jets.
The genuine electrons should not be included in the calculation of the probability, so the fraction of these events which are jets is estimated by comparing the shape of the tracker isolation distributions of two samples: events which pass all of the nominal ID criteria except for tracker isolation, which they may pass or fail, and events which are allowed to pass or fail the tracker isolation selection but must fail at least one other part of the ID.
Once the number of jets which pass both the loose ID and nominal electron ID is obtained, it is divided by the total number of loose electrons to obtain the probability.
This calculation is performed as a function of \pt\ and $\eta$, separately for each year of data taking.

Next, the probability of a jet being misidentified as an electron is used to estimate the QCD multijet, \wjets, and \gammajets backgrounds.
Events are required to pass the nominal selection, but with the nominal electron ID replaced by the loose electron ID.
To estimate the contribution from events with one misidentified electron, a subset of these events is selected in which one loose electron passes the nominal electron ID and at least one fails, and the misidentification probability is applied in such a way as to account for the fact that the loose electron was required to fail the nominal electron ID.
This double counts the contribution from events with two misidentified electrons, so this contribution must be estimated and subtracted.
This is done by selecting events with two loose electrons that fail the nominal electron ID and applying the misidentification probability twice.
Finally, the misidentified-electron background estimate is obtained by subtracting the estimated yield of events with two misidentified electrons from that of events with a single misidentified electron.

A closure test of the method is performed using a separate data sample in which exactly two electrons pass the loose ID criteria.
The yield of events where one jet is misidentified as an electron is predicted by selecting events in which both loose electrons fail the nominal ID criteria and applying the misidentification probability once.
This prediction is then compared to the yield in data where one electron is required to pass the nominal ID criteria and the other is required to fail, and the contribution from genuine electrons has been estimated from simulation and subtracted.
Then, the comparison is repeated on a sample with a selection similar to that used for BDT training.
To obtain an uncertainty on the misidentification probability, distributions of predicted and observed yields are plotted for several variables relevant to the BDT training.
Then, we consider the ratio of the predicted to the observed yield, and we find that in all bins this ratio is within 20\% of unity.
Thus we assign an uncertainty of 20\% in the probability for a jet to be misidentified as an electron.

\section{Systematic uncertainties}
\label{sec:systematics}

Systematic uncertainties in the signal efficiencies and background yields arise from various sources, and are listed in Table~\ref{tab:systematics}.

\begin{table}[hbtp]
\topcaption{Effect of systematic uncertainties in the signal efficiency and background yield for the \mlq = 1500\GeV hypothesis.}
\label{tab:systematics}
\centering
\begin{scotch}{lrr}
  Source of uncertainty                  & Signal (\%)   &   Bkg. (\%) \\
\hline
 Jet energy scale             & 0.1          &              2.2 \\
 Jet energy resolution        & 0.1          &              1.6 \\
 Electron energy scale        & 0.1          &              2.9 \\
 Electron energy resolution   & $<$0.1          &              2.1 \\
 Electron reconstruction      & 0.4          &              0.1 \\
 Electron identification      & 0.3          &              0.2 \\
 Trigger                      & $<$0.1          &              0.0 \\
 $\ptmiss$                    & $<$0.1          &              0.5 \\
 \zjets\ $\mu_\mathrm{R}$, $\mu_\mathrm{F}$ scales                    & \NA            &              1.3 \\
 \zjets\ normalization            & \NA            &             18 \\
 \ttbar\ $\mu_\mathrm{R}$, $\mu_\mathrm{F}$ scales                  & \NA            &              2.2 \\
 \ttbar\ normalization          & \NA            &              0.4 \\
 Other bkg. $\mu_\mathrm{R}$, $\mu_\mathrm{F}$ scales             & \NA            &              5.0 \\
 PDF                          & 0.6          &              6.9 \\
 Misid. electron normalization  & \NA            &              1.6 \\
 Integrated luminosity        & 0.7          &              $<$0.1 \\
 Pileup                       & 0.1          &              0.4 \\
 L1 ECAL trigger prefiring              & 0.1          &              0.2 \\
\end{scotch}
\end{table}

The uncertainties related to the \meejj\ and BDT selections are computed by either modifying the physics objects in each event passing the selection and reapplying the selection criteria, or applying appropriate event weights.
In either case, the change in the resulting yield relative to the nominal yield is taken as the effect of the systematic uncertainty.

Systematic uncertainties due to jet energy scale and resolution, and electron energy scale and resolution, are computed by shifting the parameters of the objects within the uncertainties of their measured scales and resolutions~\cite{CMS:2020uim, CMS:2016lmd}.
Electron reconstruction, identification, and trigger efficiency uncertainties are measured by varying the corresponding scale factors applied to simulated events by $\pm$1 standard deviation with respect to their nominal values.
For uncertainties in \ptmiss, variations in the electrons and jets are propagated to \ptmiss, along with $\pm$1 standard deviation variations on the scale corrections applied to energy unassociated with any reconstructed particle.

Scale uncertainties are computed by varying the renormalization ($\mu_\mathrm{R}$) and factorization ($\mu_\mathrm{F}$) scales independently by a factor of two in the matrix element calculations, yielding six combinations.
Each of the combinations results in a modified event yield, of which the maximum deviation with respect to the nominal yield is taken as the scale uncertainty.
The PDF uncertainties affecting both signal and background acceptance and background cross sections are calculated by varying the NNPDF eigenvectors as per the PDF4LHC recommendation~\cite{pdf4lhc,Buckley:2014ana}.

The background normalization uncertainty for the {\ttbar}+jets background is calculated by varying its normalization scale factor obtained in CRs (as discussed in Section~\ref{sec:background}), within its statistical uncertainty.
For the \zjets\ normalization uncertainty, a flat 20\% uncertainty is applied based on observed variations in the scale factor over the BDT input variable ranges (for {\ttbar}+jets, no variations are significant compared to the statistical uncertainties).
For all systematic uncertainties, after applying the variations, the \zjets\ and {\ttbar}+jets yields are normalized to the data in their respective CRs.

The uncertainty in the misidentified-electron background was determined in Section~\ref{sec:background} to be 20\% in the probability of one jet being misidentified as an electron.
We therefore apply 40\% total uncertainty in this yield, which is conservative considering that it applies to both the single and double misidentified jet yields.

Finally, we consider uncertainties in the integrated luminosity, pileup modeling, and L1 ECAL trigger prefiring, \ie, accepting the event in the previous bunch crossing instead of the one of interest~\cite{CMS:2020cmk}.
The uncertainty in the measurement of the integrated luminosity is taken as 0.73\%~\cite{LUM-17-003, LUM-20-001-arxiv}.
The pileup modeling uncertainty is computed by varying the total inelastic $\Pp\Pp$ cross section by $\pm$5\%~\cite{Sirunyan:2018nqx}. 
The effect of L1 ECAL trigger prefiring is accounted for with dedicated event weights, and these are varied within their uncertainties~\cite{CMS:2020cmk}.

\section{Results}
\label{sec:results}

\begin{figure}[htbp]
  \centering
  {\includegraphics[width=0.4\paperwidth]{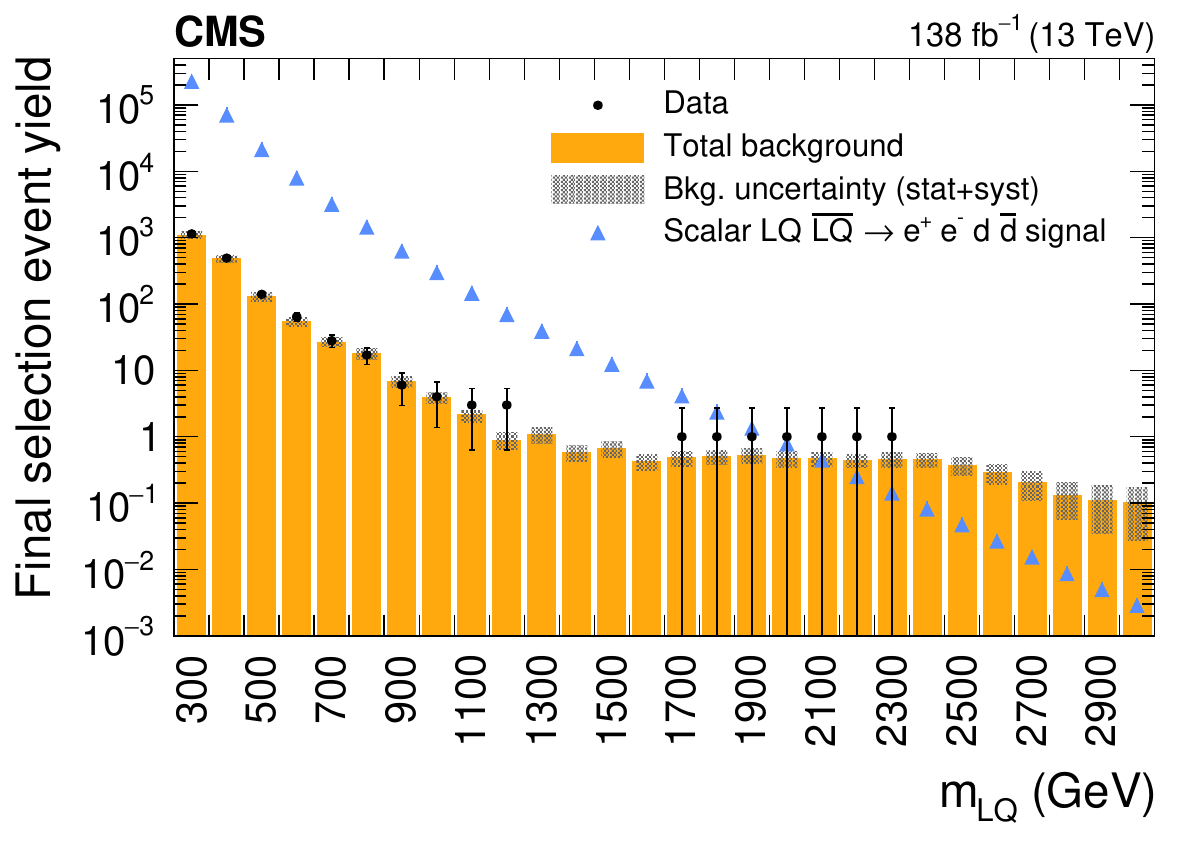}}
  \caption{Final selection event yields for scalar LQ signal, background, and data at each \mlq hypothesis considered in the analysis. The shaded band represents the total background uncertainty.}
  \label{fig:finalSelectionPlot}
\end{figure}

\begin{figure}[hbtp]
  \centering
    {\includegraphics[width=.39\textwidth]{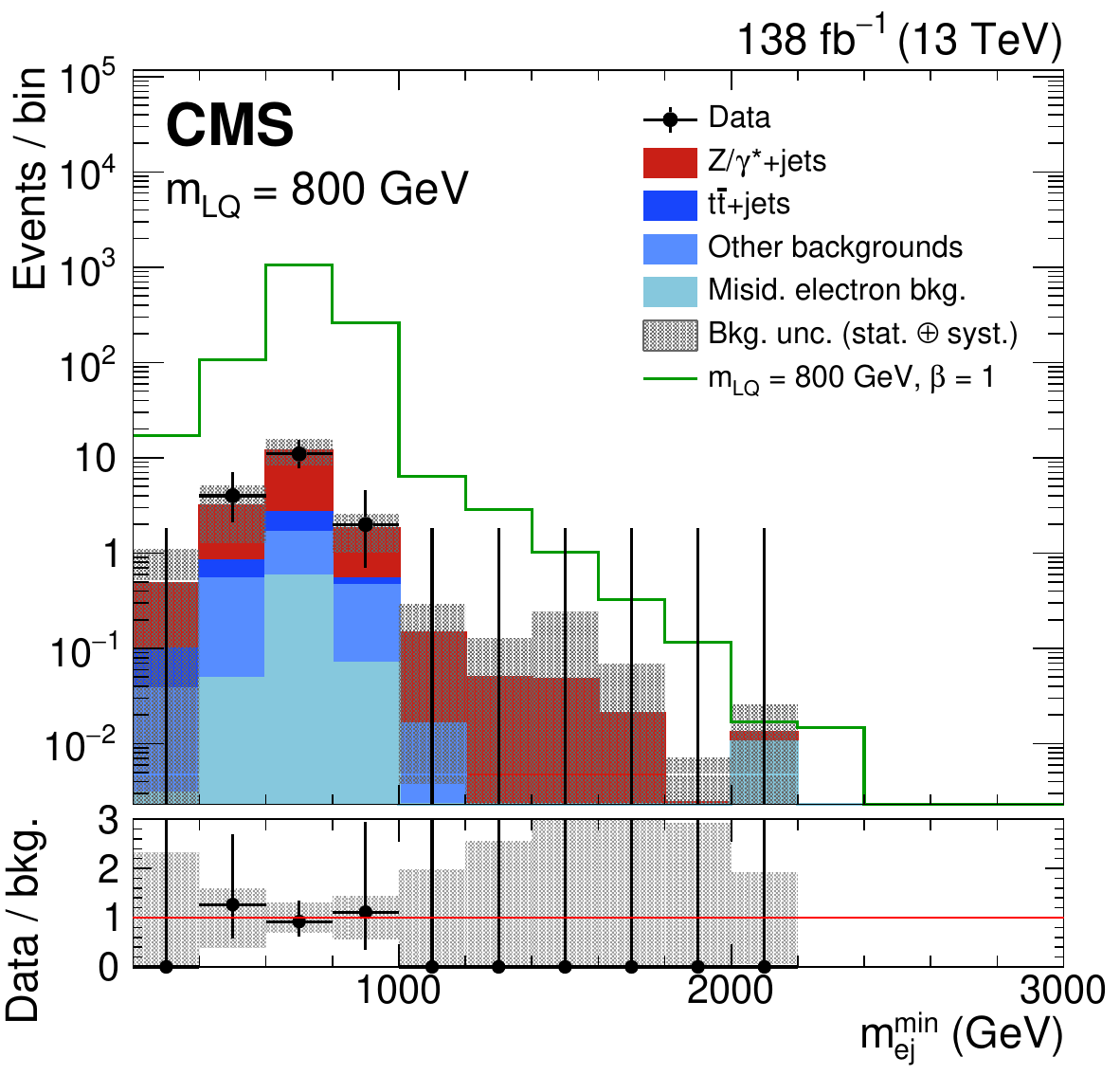}}
    {\includegraphics[width=.39\textwidth]{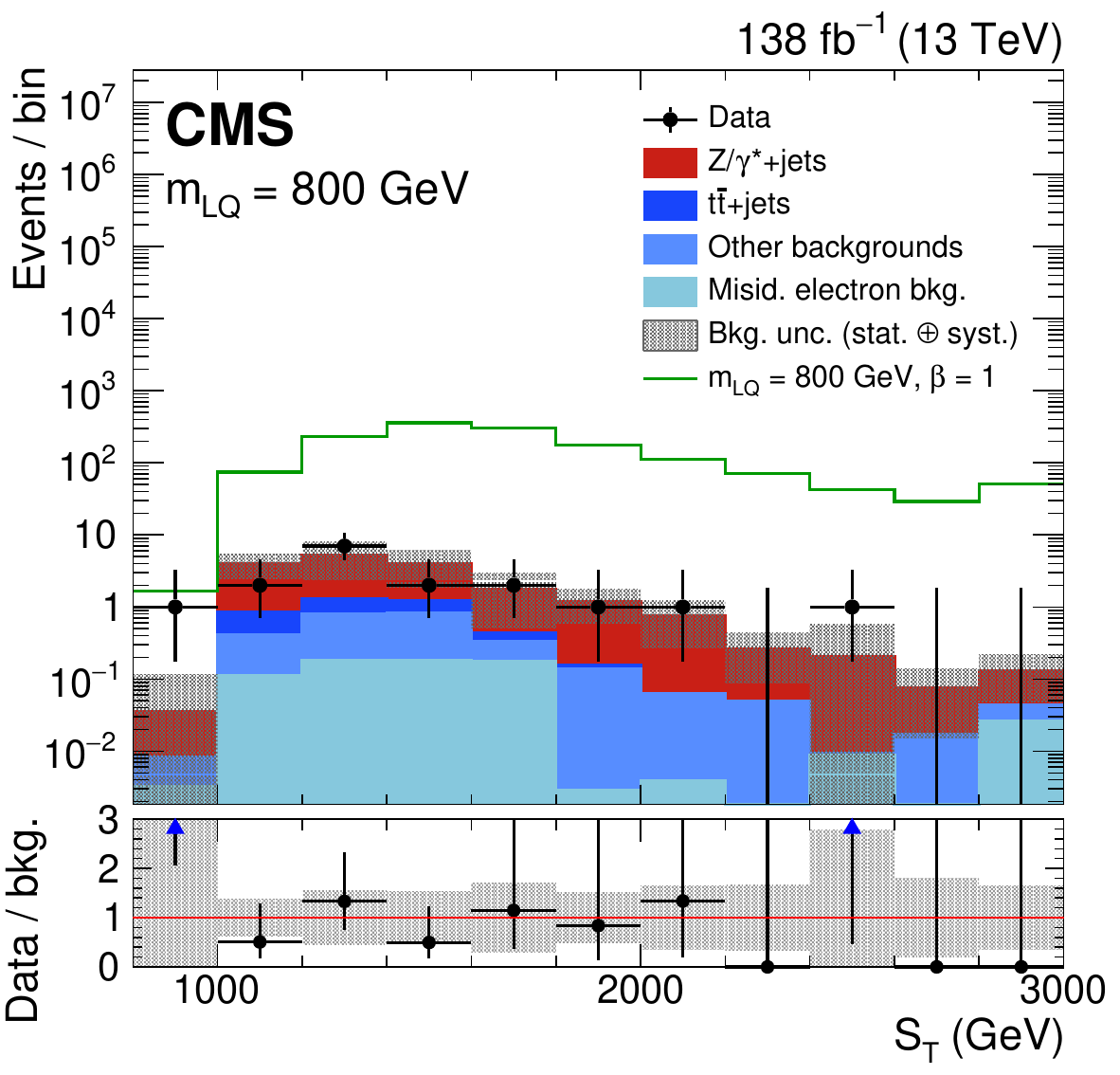}}
    {\includegraphics[width=.39\textwidth]{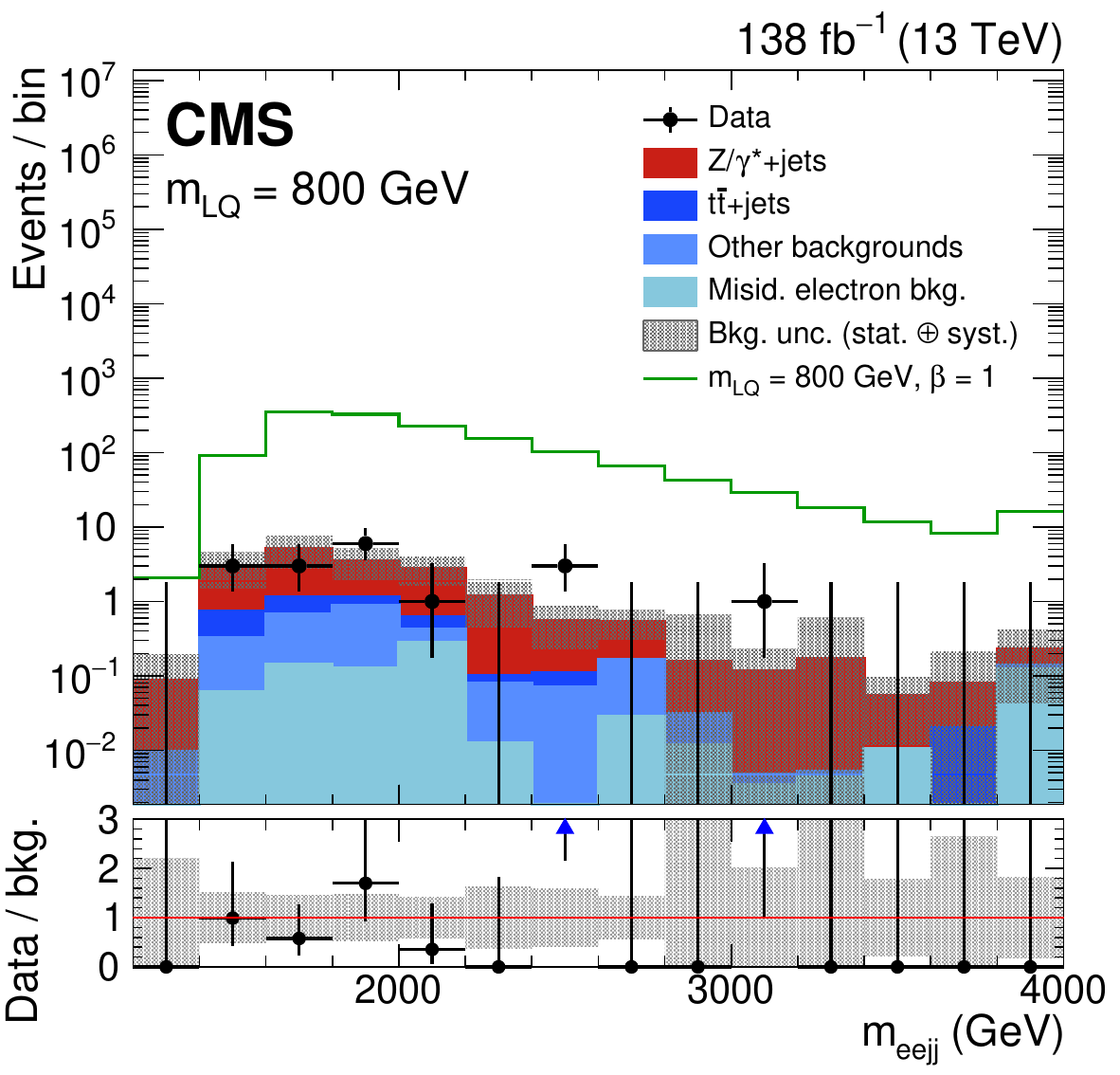}}
    \caption{Data and background comparison for events passing the
      final selection requirements for $\mlq = 800\GeV$
      for \mejmin, \st, and \meejj.
      The signal prediction for the scalar $\mlq = 800\GeV$ hypothesis is
      overlaid on the plots.
      Notations as in Fig.~\ref{fig:preselPlots}.
    }
    \label{fig:finalPlots}
\end{figure}

After applying the final selection criteria,
the data are compared to the expected SM background yield for each \mlq hypothesis.
The final-selection event yields for scalar LQ signal, background and data at each \mlq hypothesis are shown in Table~\ref{tab:eventYields} and Fig.~\ref{fig:finalSelectionPlot}, illustrating the agreement of the data with the expected background.
Distributions of \st, \mejmin, and \meejj at the final selection for the LQ mass hypothesis of 800\GeV are shown in Fig.~\ref{fig:finalPlots}.

\begin{table*}[hbtp]
  \centering
  \topcaption{Event yields after applying the optimized BDT selection criteria for scalar LQs, background, and data. Uncertainties represent statistical and systematic components added in quadrature.}
  \def\arraystretch{1.5}
    \cmsTable{
      \begin{scotch}{lccccccc}
      \mlq (GeV) & $\text{LQ}$ $\overline{\text{LQ}}\to\Pep\Pem\PQd$ $\overline{\PQd}$ & \zjets & {\ttbar}+jets & Misid. electron & Other bkg. & Total bkg. & Data \\
      \hline
300 & $228200 \pm 3400$ & $690 \pm 130$ & $274 \pm 31$ & $28 \pm 11$ & $109.3 \pm 9.7$ & $1100 \pm 140$ & 1141 \\
400 & $70900 \pm 1100$ & $316 \pm 60$ & $97 \pm 10$ & $19 \pm 11$ & $47.3 \pm 6.7$ & $479 \pm 61$ & 492 \\
500 & $21440 \pm 340$ & $95 \pm 18$ & $19.1 \pm 2.1$ & $3.9 \pm 1.5$ & $11.1 \pm 1.2$ & $129 \pm 18$ & 140 \\
600 & $7940 \pm 120$ & $42.0 \pm 8.2$ & $6.30 \pm 0.66$ & $1.45 \pm 0.51$ & $5.0 \pm 1.0$ & $54.7 \pm 8.3$ & 64 \\
700 & $3208 \pm 49$ & $20.3 \pm 4.0$ & $2.21 \pm 0.29$ & $0.82 \pm 0.29$ & $3.51 \pm 0.78$ & $26.8 \pm 4.2$ & 28 \\
800 & $1449 \pm 21$ & $13.8 \pm 2.8$ & $1.45 \pm 0.22$ & $0.67 \pm 0.24$ & $2.04 \pm 0.74$ & $17.9 \pm 3.1$ & 17 \\
900 & $629.5 \pm 9.5$ & $5.4 \pm 1.2$ & $0.226 \pm 0.037$ & $0.257 \pm 0.093$ & $0.94 \pm 0.29$ & $6.8 \pm 1.3$ & 6 \\
1000 & $299.4 \pm 4.6$ & $2.95 \pm 0.67$ & $0.196 \pm 0.036$ & $0.200 \pm 0.074$ & $0.53 \pm 0.10$ & $3.87 \pm 0.74$ & 4 \\
1100 & $146.2 \pm 2.4$ & $1.72 \pm 0.39$ & $0.0344 \pm 0.0073$ & $0.126 \pm 0.049$ & $0.28 \pm 0.25$ & $2.15 \pm 0.50$ & 3 \\
1200 & $69.9 \pm 1.3$ & $0.71 \pm 0.19$ & $0.0255 \pm 0.0059$ & $0.028 \pm 0.010$ & $0.13 \pm 0.12$ & $0.89 \pm 0.25$ & 3 \\
1300 & $39.14 \pm 0.70$ & $0.93 \pm 0.26$ & $0.0255 \pm 0.0054$ & $0.0146 \pm 0.0053$ & $0.100 \pm 0.088$ & $1.07 \pm 0.29$ & 0 \\
1400 & $21.34 \pm 0.38$ & $0.46 \pm 0.12$ & $0.0255 \pm 0.0079$ & $0.028 \pm 0.011$ & $0.069 \pm 0.063$ & $0.58 \pm 0.16$ & 0 \\
1500 & $12.41 \pm 0.21$ & $0.58 \pm 0.16$ & $0.0253 \pm 0.0068$ & $0.0263 \pm 0.0098$ & $0.038 \pm 0.034$ & $0.67 \pm 0.17$ & 0 \\
1600 & $6.96 \pm 0.12$ & $0.366 \pm 0.081$ & $0.000 \pm 0.028$ & $0.027 \pm 0.011$ & $0.028 \pm 0.028$ & $0.42 \pm 0.11$ & 0 \\
1700 & $4.137 \pm 0.065$ & $0.431 \pm 0.092$ & $0.000 \pm 0.029$ & $0.031 \pm 0.012$ & $0.017 \pm 0.020$ & $0.48 \pm 0.12$ & 1 \\
1800 & $2.368 \pm 0.035$ & $0.412 \pm 0.089$ & $0.000 \pm 0.029$ & $0.070 \pm 0.036$ & $0.017 \pm 0.017$ & $0.50 \pm 0.12$ & 1 \\
1900 & $1.351 \pm 0.019$ & $0.412 \pm 0.089$ & $0.000 \pm 0.027$ & $0.070 \pm 0.036$ & $0.044 \pm 0.041$ & $0.53 \pm 0.14$ & 1 \\
2000 & $0.783 \pm 0.010$ & $0.402 \pm 0.089$ & $0.000 \pm 0.030$ & $0.033 \pm 0.013$ & $0.037 \pm 0.037$ & $0.47 \pm 0.13$ & 1 \\
2100 & $0.4461 \pm 0.0058$ & $0.374 \pm 0.081$ & $0.025 \pm 0.011$ & $0.034 \pm 0.014$ & $0.037 \pm 0.041$ & $0.47 \pm 0.11$ & 1 \\
2200 & $0.2512 \pm 0.0032$ & $0.371 \pm 0.082$ & $0.025 \pm 0.011$ & $0.037 \pm 0.015$ & $0.008 \pm 0.016$ & $0.441 \pm 0.098$ & 1 \\
2300 & $0.1426 \pm 0.0018$ & $0.377 \pm 0.081$ & $0.000 \pm 0.029$ & $0.072 \pm 0.035$ & $0.0063 \pm 0.0078$ & $0.45 \pm 0.12$ & 1 \\
2400 & $(8.17 \pm 0.10)\times 10^{-2}$ & $0.340 \pm 0.075$ & $0.0247 \pm 0.0099$ & $0.078 \pm 0.040$ & $0.0060 \pm 0.0085$ & $0.45 \pm 0.10$ & 0 \\
2500 & $(4.737 \pm 0.059)\times 10^{-2}$ & $0.295 \pm 0.070$ & $0.000 \pm 0.030$ & $0.072 \pm 0.036$ & $0.0059 \pm 0.0078$ & $0.37 \pm 0.11$ & 0 \\
2600 & $(2.683 \pm 0.033)\times 10^{-2}$ & $0.229 \pm 0.057$ & $0.000 \pm 0.032$ & $0.055 \pm 0.032$ & $0.0006 \pm 0.0061$ & $0.285 \pm 0.095$ & 0 \\
2700 & $(1.541 \pm 0.018)\times 10^{-2}$ & $0.154 \pm 0.056$ & $0.000 \pm 0.057$ & $0.050 \pm 0.049$ & $0.001 \pm 0.022$ & $0.205 \pm 0.097$ & 0 \\
2800 & $(8.675 \pm 0.099)\times 10^{-3}$ & $0.114 \pm 0.044$ & $0.000 \pm 0.057$ & $0.016 \pm 0.016$ & $0.001 \pm 0.022$ & $0.131 \pm 0.075$ & 0 \\
2900 & $(4.973 \pm 0.057)\times 10^{-3}$ & $0.093 \pm 0.042$ & $0.000 \pm 0.057$ & $0.016 \pm 0.016$ & $0.001 \pm 0.022$ & $0.109 \pm 0.075$ & 0 \\
3000 & $(2.878 \pm 0.033)\times 10^{-3}$ & $0.084 \pm 0.041$ & $0.000 \pm 0.057$ & $0.016 \pm 0.016$ & $0.001 \pm 0.022$ & $0.101 \pm 0.074$ & 0 \\
      \end{scotch}
      }
\label{tab:eventYields}
\end{table*}

\begin{figure}[htbp]
    \centering
    \includegraphics[width=0.41\paperwidth]{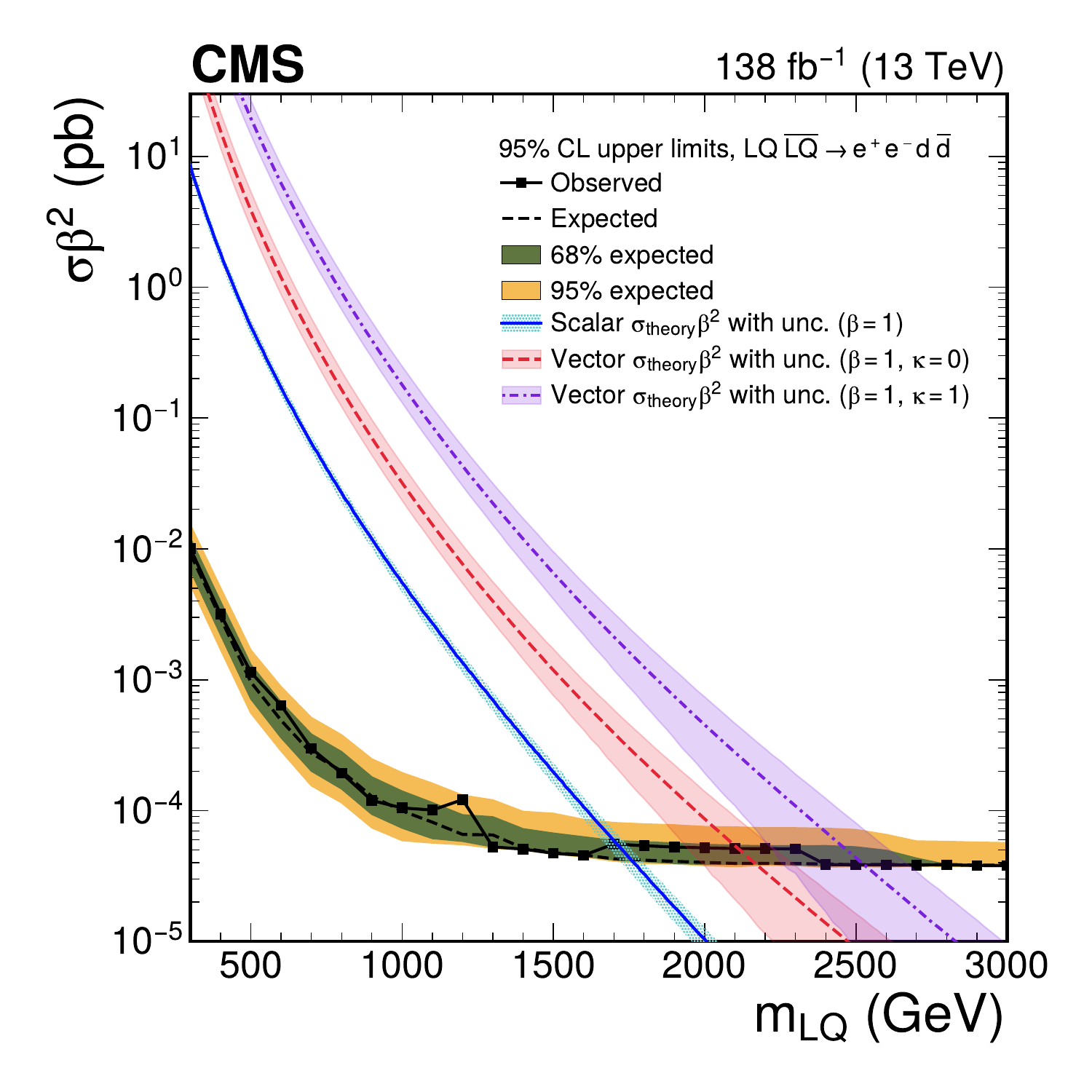}
    \caption{Upper limits on the LQ pair production cross section times $\beta^{2}$ at 95\% confidence level for the light-quark decay channel.
    The green and yellow bands indicate the central 68 and 95\% confidence intervals of the expected limits under the background-only hypothesis, respectively.
    Theoretical signal cross sections as a function of mass (colored lines) and their uncertainties (translucent bands) are shown for scalar LQs and two vector LQ scenarios with $\beta=1$.
    Limits are calculated at 100\GeV intervals, and the interpolations between masses are straight lines connecting neighboring mass points.}
    \label{fig:DEleLimits}
\end{figure}

Fully frequentist upper limits on the product of the production cross section and the square of the branching fraction $\beta^2$ at 95\% \CL are set as a function of \mlq for 
scalar LQs decaying to light quarks and electrons (Fig.~\ref{fig:DEleLimits}).
This is done using toy experiments, with the modified frequentist \CLs criterion~\cite{CLS1, CLS2}, using the LHC profile likelihood ratio~\cite{CMS-NOTE-2011-005} as the test statistic.
Systematic uncertainties are considered as nuisance parameters with log-normal constraints.
Statistical modeling and signal extraction calculations are performed using the \textsc{combine} software package~\cite{combinePaper}. 

\begin{figure}[htbp]
    \centering
    \includegraphics[width=0.4\paperwidth]{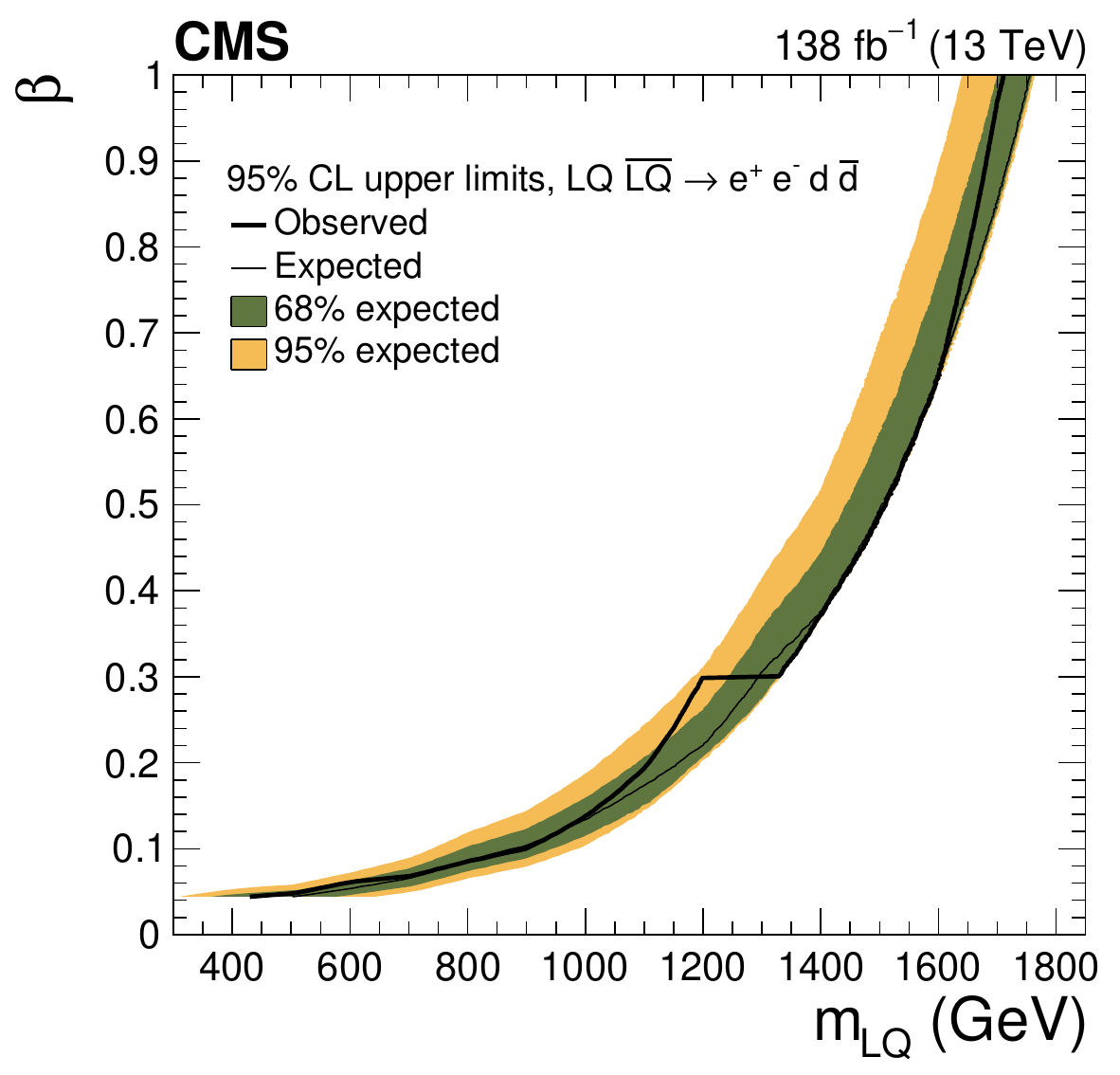}
    \caption{
    Exclusion limits on the scalar LQs at 95\% confidence level in the \mlq\ vs. $\beta$ plane for the light-quark decay channel.
    The region above the observed curve is excluded at 95\% \CL.
    The green and yellow bands indicate the central 68 and 95\% confidence intervals of the expected lower mass limits under the background-only hypothesis, respectively.
    The shape of the limit line is due to interpolation of the cross section limits between the generated LQ mass points shown in Fig.~\ref{fig:DEleLimits}.
    }
    \label{fig:betaScan}
\end{figure}

The lower mass limit for the case $\beta=1$ is 1710\GeV (1760\GeV  median expected) for light-quark decay.
This limit was obtained assuming the electron plus \PQd quark decay of the LQ. However, in the absence of a specific quark flavor selection, the same or a similar sensitivity is expected for all quarks, except for the top quark, with no modification to the procedure discussed in the preceding sections.
This is confirmed by applying the analysis to signal samples with LQs decaying to a \PQb quark plus an electron, obtaining a lower mass limit not significantly different from the limit set with the \PQd quark samples.
Lower mass limits for scalar LQ decay to light quarks for a range of $\beta$ values at 95\% \CL are shown in Fig.~\ref{fig:betaScan}.
With the top squark pair-production cross sections used in Ref.~\cite{ATLAS:2020dsk}, which are slightly higher at high masses than the scalar LQ pair-production cross sections used here, the observed (expected) lower mass limit is 1760\GeV (1810\GeV ).

Additionally, the cross section limits in Fig.~\ref{fig:DEleLimits} are used to set lower mass limits on vector LQ production in both the minimal ($\kappa=0$) and Yang--Mills, ($\kappa=1$) coupling scenarios.
The lower mass limits for $\beta=1$ are 2110\GeV  (2170\GeV  median expected) for the minimal coupling and 2530\GeV  (2530\GeV  median expected) for the Yang--Mills coupling.

\section{Summary}
\label{sec:summary}

A search has been performed for pair production of scalar and vector leptoquarks (LQs)
that couple to an electron and a quark.
The search is based on 2016--2018 proton-proton collision data collected at a
center-of-mass energy of 13\TeV\ with the CMS detector at the LHC,
corresponding to an integrated luminosity of 138~fb$^{-1}$.
The data are found to be in agreement with the standard model background expectation.
A lower (expected) mass limit at 95\% confidence level is set on the scalar LQ
mass at 1710 (1760)\GeV  for $\beta=1$, where $\beta$ is the 
branching fraction of the LQ decay to an electron and a quark.
The lower mass limit for decays to light quarks and \PQb quarks are found to be not significantly different.
The results are also interpreted as limits on vector
LQs in the minimal and the Yang--Mills coupling
scenarios, setting (expected) lower mass limits of 2110 (2170) and 2530 (2530)\GeV , respectively, for $\beta=1$.

\begin{acknowledgments}
We congratulate our colleagues in the CERN accelerator departments for the excellent performance of the LHC and thank the technical and administrative staffs at CERN and at other CMS institutes for their contributions to the success of the CMS effort. In addition, we gratefully acknowledge the computing centers and personnel of the Worldwide LHC Computing Grid and other centers for delivering so effectively the computing infrastructure essential to our analyses. Finally, we acknowledge the enduring support for the construction and operation of the LHC, the CMS detector, and the supporting computing infrastructure provided by the following funding agencies: SC (Armenia), BMFWF and FWF (Austria); FNRS and FWO (Belgium); CNPq, CAPES, FAPERJ, FAPERGS, and FAPESP (Brazil); MES and BNSF (Bulgaria); CERN; CAS, MoST, and NSFC (China); MINCIENCIAS (Colombia); MSES and CSF (Croatia); RIF (Cyprus); SENESCYT (Ecuador); ERC PRG and PSG, TARISTU24-TK10 and MoER TK202 (Estonia); Academy of Finland, MEC, and HIP (Finland); CEA and CNRS/IN2P3 (France); SRNSF (Georgia); BMFTR, DFG, and HGF (Germany); GSRI (Greece); MATE and NKFIH (Hungary); DAE and DST (India); IPM (Iran); SFI (Ireland); INFN (Italy); MSIT and NRF (Republic of Korea); MES (Latvia); LMTLT (Lithuania); MOE and UM (Malaysia); BUAP, CINVESTAV, CONACYT, LNS, SEP, and UASLP-FAI (Mexico); MOS (Montenegro); MBIE (New Zealand); PAEC (Pakistan); MSHE, NSC, and NAWA (Poland); FCT (Portugal);  MESTD (Serbia); MICIU/AEI and PCTI (Spain); MOSTR (Sri Lanka); Swiss Funding Agencies (Switzerland); NSTC (Taiwan); MHESI (Thailand); TUBITAK and TENMAK (T\"{u}rkiye); NASU (Ukraine); STFC (United Kingdom); DOE and NSF (USA).

\begin{sloppypar}
\setlength\emergencystretch{\hsize}
\hyphenation{Rachada-pisek} Individuals have received support from the Marie-Curie programme and the European Research Council and Horizon 2020 Grant, contract Nos.\ 675440, 724704, 752730, 758316, 765710, 824093, 101115353, 101002207, 101001205, and COST Action CA16108 (European Union); the Leventis Foundation; the Alfred P.\ Sloan Foundation; the Alexander von Humboldt Foundation; the Science Committee, project no. 22rl-037 (Armenia); the Fonds pour la Formation \`a la Recherche dans l'Industrie et dans l'Agriculture (FRIA) and Fonds voor Wetenschappelijk Onderzoek contract No. 1228724N (Belgium); the Beijing Municipal Science \& Technology Commission, No. Z191100007219010, the Fundamental Research Funds for the Central Universities, the Ministry of Science and Technology of China under Grant No. 2023YFA1605804, the Natural Science Foundation of China under Grant No. 12535004, and USTC Research Funds of the Double First-Class Initiative No.\ YD2030002017 (China); the Ministry of Education, Youth and Sports (MEYS) of the Czech Republic; the Shota Rustaveli National Science Foundation (Georgia); the Deutsche Forschungsgemeinschaft (DFG), among others, under Germany's Excellence Strategy -- EXC 2121 ``Quantum Universe" -- 390833306, and under project number 400140256 - GRK2497; the Hellenic Foundation for Research and Innovation (HFRI), Project Number 2288 (Greece); the Hungarian Academy of Sciences, the New National Excellence Program - \'UNKP, the NKFIH research grants K 131991, K 138136, K 143460, K 143477, K 147557, K 146913, K 146914, K 147048, TKP2021-NKTA-64, 2026-4.1.1-MISSZI\'{O}K-2026-00005 and 2025-1.1.5-NEMZ\_KI-2025-00004, and MATE KKP and KKPCs Research Excellence and Flagship Research Groups grants (Hungary); the Council of Science and Industrial Research, India; ICSC -- National Research Center for High Performance Computing, Big Data and Quantum Computing, FAIR -- Future Artificial Intelligence Research, and CUP I53D23001070006 (Mission 4 Component 1), funded by the NextGenerationEU program, the Italian Ministry of University and Research (MUR) under Bando PRIN 2022 -- CUP I53C24002390006, PRIN PRIMULA 2022RBYK7T (Italy); the Latvian Council of Science; the Ministry of Science and Higher Education, project no. 2022/WK/14, and the National Science Center, contracts Opus 2021/41/B/ST2/01369, 2021/43/B/ST2/01552, 2023/49/B/ST2/03273, and the NAWA contract BPN/PPO/2021/1/00011 (Poland); the Funda\c{c}\~ao para a Ci\^encia e a Tecnologia (Portugal); the National Priorities Research Program by Qatar National Research Fund;  MICIU/AEI/10.13039/501100011033, ERDF/EU, ``European Union NextGenerationEU/PRTR", projects PID2022-142604OB-C21, PID2022-139519OB-C21, PID2023-147706NB-I00, PID2023-148896NB-I00, PID2023-146983NB-I00, PID2023-147115NB-I00, PID2023-148418NB-C41, PID2023-148418NB-C42, PID2023-148418NB-C43, PID2023-148418NB-C44, PID2024-158190NB-C22, RYC2021-033305-I, RYC2024-048719-I, CNS2023-144781, CNS2024-154769 and Plan de Ciencia, Tecnolog{\'i}a e Innovaci{\'o}n de Asturias, Spain; the Chulalongkorn Academic into Its 2nd Century Project Advancement Project, the National Science, Research and Innovation Fund program IND\_FF\_68\_369\_2300\_097, and the Program Management Unit for Human Resources \& Institutional Development, Research and Innovation, grant B39G680009 (Thailand); the Eric \& Wendy Schmidt Fund for Strategic Innovation through the CERN Next Generation Triggers project under grant agreement number SIF-2023-004; the Kavli Foundation; the Nvidia Corporation; the SuperMicro Corporation; the Welch Foundation, contract C-1845; and the Weston Havens Foundation (USA).
\end{sloppypar}
\end{acknowledgments}\section*{Data availability} Release and preservation of data used by the CMS Collaboration as the basis for publications is guided by the  \href{https://doi.org/10.7483/OPENDATA.CMS.1BNU.8V1W}{CMS data preservation, re-use and open access policy}.

\bibliography{auto_generated}

@ARTICLE{gut0,
	AUTHOR=	"Pati, J. C. and Salam, A.",
	TITLE=	"Unified Lepton-Hadron Symmetry and a Gauge Theory of the Basic Interactions",
	JOURNAL=	"Phys. Rev. D",
	VOLUME=	"8",
	PAGES=	"1240",
	DOI=	"10.1103/PhysRevD.8.1240",
	YEAR=	"1973",
}

@ARTICLE{gut1,
	AUTHOR=	"Pati, J. C. and Salam, A.",
	TITLE=	"Lepton number as the fourth \lq color{\rq}",
	JOURNAL=	"Phys. Rev. D",
	VOLUME=	"10",
	PAGES=	"275",
	DOI=	"10.1103/PhysRevD.10.275",
	YEAR=	"1974",
}

@ARTICLE{gut2,
	AUTHOR=	"Georgi, H. and Glashow, S. L.",
	TITLE=	"Unity of All Elementary-Particle Forces",
	JOURNAL=	"Phys. Rev. Lett.",
	VOLUME=	"32",
	PAGES=	"438",
	DOI=	"10.1103/PhysRevLett.32.438",
	YEAR=	"1974",
}

@ARTICLE{gut3,
	AUTHOR=	"Murayama, H. and Yanagida, T.",
	TITLE=	"A viable {SU(5) GUT} with light leptoquark bosons",
	JOURNAL=	"Mod. Phys. Lett. A",
	VOLUME=	"7",
	PAGES=	"147",
	DOI=	"10.1142/S0217732392000070",
	YEAR=	"1992",
}

@ARTICLE{gut4,
	AUTHOR=	"Fritzsch, H. and Minkowski, P.",
	TITLE=	"Unified Interactions of Leptons and Hadrons",
	JOURNAL=	"Ann. Phys.",
	VOLUME=	"93",
	PAGES=	"193",
	DOI=	"10.1016/0003-4916(75)90211-0",
	YEAR=	"1975",
}

@ARTICLE{gut5,
	AUTHOR=	"Senjanovi{\'c}, G. and Sokorac, A.",
	TITLE=	"Light Lepto-quarks in {SO(10)}",
	JOURNAL=	"Z. Phys. C",
	VOLUME=	"20",
	PAGES=	"255",
	DOI=	"10.1007/BF01574858",
	YEAR=	"1983",
}

@ARTICLE{gut6,
	AUTHOR=	"Frampton, P. H. and Lee, B.-H.",
	TITLE=	"{SU(15)} Grand Unification",
	JOURNAL=	"Phys. Rev. Lett.",
	VOLUME=	"64",
	PAGES=	"619",
	DOI=	"10.1103/PhysRevLett.64.619",
	YEAR=	"1990",
}

@ARTICLE{gut7,
	AUTHOR=	"Frampton, P. H. and Kephart, T. W.",
	TITLE=	"Higgs sector and proton decay in {SU(15)} grand unification",
	JOURNAL=	"Phys. Rev. D",
	VOLUME=	"42",
	PAGES=	"3892",
	DOI=	"10.1103/PhysRevD.42.3892",
	YEAR=	"1990",
}

@ARTICLE{technicolor1,
	AUTHOR=	"Dimopoulos, S. and Susskind, L.",
	TITLE=	"Mass without scalars",
	JOURNAL=	"Nucl. Phys. B",
	VOLUME=	"155",
	PAGES=	"237",
	DOI=	"10.1016/0550-3213(79)90364-X",
	YEAR=	"1979",
}

@ARTICLE{technicolor2,
	AUTHOR=	"Dimopoulos, S.",
	TITLE=	"Technicoloured signatures",
	JOURNAL=	"Nucl. Phys. B",
	VOLUME=	"168",
	PAGES=	"69",
	DOI=	"10.1016/0550-3213(80)90277-1",
	YEAR=	"1980",
}

@ARTICLE{technicolor3,
	AUTHOR=	"Eichten, E. and Lane, K.",
	TITLE=	"Dynamical breaking of weak interaction symmetries",
	JOURNAL=	"Phys. Lett. B",
	VOLUME=	"90",
	PAGES=	"125",
	DOI=	"10.1016/0370-2693(80)90065-9",
	YEAR=	"1980",
}

@ARTICLE{superstring_e6,
	AUTHOR=	"Hewett, J. L. and Rizzo, T. G.",
	TITLE=	"Low-energy phenomenology of superstring-inspired {E$_{6}$} models",
	JOURNAL=	"{Phys. Rept.}",
	YEAR=	"1989",
	VOLUME=	"183",
	PAGES=	"193",
	DOI=	"10.1016/0370-1573(89)90071-9",
}

@ARTICLE{composite,
	AUTHOR=	"Schrempp, B. and Schrempp, F.",
	TITLE=	"Light Leptoquarks",
	JOURNAL=	"Phys. Lett. B",
	VOLUME=	"153",
	PAGES=	"101",
	DOI=	"10.1016/0370-2693(85)91450-9",
	YEAR=	"1985",
}

@ARTICLE{mBRW,
	AUTHOR=	"Buchm{\"u}ller, W. and R{\"u}ckl, R. and Wyler, D.",
	TITLE=	"Leptoquarks in lepton-quark collisions",
	JOURNAL=	"Phys. Lett. B",
	VOLUME=	"191",
	PAGES=	"442",
	DOI=	"10.1016/0370-2693(87)90637-X",
	YEAR=	"1987",
}

@ARTICLE{KUZE20031,
	TITLE=	"Search for particles and forces beyond the standard model in high energy lepton-hadron and hadron-hadron collisions",
	JOURNAL=	"Prog. Part. Nucl. Phys.",
	VOLUME=	"50",
	PAGES=	"1",
	YEAR=	"2003",
	ISSN=	"0146-6410",
	DOI=	"10.1016/S0146-6410(02)00176-X",
	AUTHOR=	"M. Kuze and Y. Sirois",
	ARCHIVEPREFIX=	"arXiv",
	EPRINT=	"hep-ex/0211048",
}

@ARTICLE{Dorsner:2016wpm,
	AUTHOR=	"Dor{\v s}ner, I. and Fajfer, S. and Greljo, A. and Kamenik, J. F. and Ko{\v s}nik, N.",
	TITLE=	"{Physics of leptoquarks in precision experiments and at particle colliders}",
	EPRINT=	"1603.04993",
	ARCHIVEPREFIX=	"arXiv",
	PRIMARYCLASS=	"hep-ph",
	DOI=	"10.1016/j.physrep.2016.06.001",
	JOURNAL=	"Phys. Rep.",
	VOLUME=	"641",
	PAGES=	"1",
	YEAR=	"2016",
}

@ARTICLE{Diaz:2017lit,
	AUTHOR=	"Diaz, Bastian and Schmaltz, Martin and Zhong, Yi-Ming",
	TITLE=	"{The leptoquark hunter's guide: pair production}",
	EPRINT=	"1706.05033",
	ARCHIVEPREFIX=	"arXiv",
	PRIMARYCLASS=	"hep-ph",
	DOI=	"10.1007/JHEP10(2017)097",
	JOURNAL=	"JHEP",
	VOLUME=	"10",
	PAGES=	"097",
	YEAR=	"2017",
}

@ARTICLE{Buttazzo:2017ixm,
	AUTHOR=	"Buttazzo, Dario and Greljo, Admir and Isidori, Gino and Marzocca, David",
	TITLE=	"{B-physics anomalies: a guide to combined explanations}",
	EPRINT=	"1706.07808",
	ARCHIVEPREFIX=	"arXiv",
	PRIMARYCLASS=	"hep-ph",
	REPORTNUMBER=	"ZU-TH-18-17",
	DOI=	"10.1007/JHEP11(2017)044",
	JOURNAL=	"JHEP",
	VOLUME=	"11",
	PAGES=	"044",
	YEAR=	"2017",
}

@ARTICLE{Calibbi:2017qbu,
	AUTHOR=	"Calibbi, Lorenzo and Crivellin, Andreas and Li, Tianjun",
	TITLE=	"{Model of vector leptoquarks in view of the $B$-physics anomalies}",
	EPRINT=	"1709.00692",
	ARCHIVEPREFIX=	"arXiv",
	PRIMARYCLASS=	"hep-ph",
	REPORTNUMBER=	"PSI-PR-12-17",
	DOI=	"10.1103/PhysRevD.98.115002",
	JOURNAL=	"Phys. Rev. D",
	VOLUME=	"98",
	PAGES=	"115002",
	YEAR=	"2018",
}

@ARTICLE{Hiller:2018wbv,
	AUTHOR=	"Hiller, Gudrun and Loose, Dennis and Ni{\v{s}}and{\v{z}}i{\'{c}}, Ivan",
	TITLE=	"{Flavorful leptoquarks at hadron colliders}",
	EPRINT=	"1801.09399",
	ARCHIVEPREFIX=	"arXiv",
	PRIMARYCLASS=	"hep-ph",
	REPORTNUMBER=	"DO-TH 17/27, TTP18-008, DO-TH-17-27",
	DOI=	"10.1103/PhysRevD.97.075004",
	JOURNAL=	"Phys. Rev. D",
	VOLUME=	"97",
	PAGES=	"075004",
	YEAR=	"2018",
}

@ARTICLE{BaBar:2012obs,
	AUTHOR=	"Lees, J. P. and others",
	COLLABORATION=	"BaBar",
	TITLE=	"{Evidence for an excess of $\bar{B} \to D^{(*)} \tau^-\bar{\nu}_ \tau$ decays}",
	EPRINT=	"1205.5442",
	ARCHIVEPREFIX=	"arXiv",
	PRIMARYCLASS=	"hep-ex",
	REPORTNUMBER=	"BABAR-PUB-12-012, SLAC-PUB-15028",
	DOI=	"10.1103/PhysRevLett.109.101802",
	JOURNAL=	"Phys. Rev. Lett.",
	VOLUME=	"109",
	PAGES=	"101802",
	YEAR=	"2012",
}

@ARTICLE{BaBar:2013mob,
	AUTHOR=	"Lees, J. P. and others",
	COLLABORATION=	"BaBar",
	TITLE=	"{Measurement of an excess of $\bar{B} \to D^{(*)}\tau^- \bar{\nu}_ \tau$ decays and implications for charged Higgs bosons}",
	EPRINT=	"1303.0571",
	ARCHIVEPREFIX=	"arXiv",
	PRIMARYCLASS=	"hep-ex",
	REPORTNUMBER=	"BABAR-PUB-13-001, SLAC-PUB-15381",
	DOI=	"10.1103/PhysRevD.88.072012",
	JOURNAL=	"Phys. Rev. D",
	VOLUME=	"88",
	PAGES=	"072012",
	YEAR=	"2013",
}

@ARTICLE{Belle:2015qfa,
	AUTHOR=	"Huschle, M. and others",
	COLLABORATION=	"Belle",
	TITLE=	"{Measurement of the branching ratio of $\bar{B} \to D^{(\ast)} \tau ^- \bar{\nu}_\tau$ relative to $\bar{B} \to D^{(\ast)} \ell^- \bar{ \nu}_\ell$ decays with hadronic tagging at Belle}",
	EPRINT=	"1507.03233",
	ARCHIVEPREFIX=	"arXiv",
	PRIMARYCLASS=	"hep-ex",
	REPORTNUMBER=	"KEK-REPORT-2015-18",
	DOI=	"10.1103/PhysRevD.92.072014",
	JOURNAL=	"Phys. Rev. D",
	VOLUME=	"92",
	PAGES=	"072014",
	YEAR=	"2015",
}

@ARTICLE{Belle:2016dyj,
	AUTHOR=	"Hirose, S. and others",
	COLLABORATION=	"Belle",
	TITLE=	"{Measurement of the $\tau$ lepton polarization and $R(D^*)$ in the decay $\bar{B} \to D^* \tau^- \bar{\nu}_\tau$}",
	EPRINT=	"1612.00529",
	ARCHIVEPREFIX=	"arXiv",
	PRIMARYCLASS=	"hep-ex",
	REPORTNUMBER=	"KEK-PREPRINT-2016-53, BELLE-PREPRINT-2016-14",
	DOI=	"10.1103/PhysRevLett.118.211801",
	JOURNAL=	"Phys. Rev. Lett.",
	VOLUME=	"118",
	PAGES=	"211801",
	YEAR=	"2017",
}

@ARTICLE{Belle:2017ilt,
	AUTHOR=	"Hirose, S. and others",
	COLLABORATION=	"Belle",
	TITLE=	"{Measurement of the $\tau$ lepton polarization and $R(D^*)$ in the decay $\bar{B} \rightarrow D^* \tau^- \bar{\nu}_\tau$ with one-prong hadronic $\tau$ decays at Belle}",
	EPRINT=	"1709.00129",
	ARCHIVEPREFIX=	"arXiv",
	PRIMARYCLASS=	"hep-ex",
	REPORTNUMBER=	"KEK-PREPRINT-2017-26, BELLE-PREPRINT-2017-18",
	DOI=	"10.1103/PhysRevD.97.012004",
	JOURNAL=	"Phys. Rev. D",
	VOLUME=	"97",
	PAGES=	"012004",
	YEAR=	"2018",
}

@ARTICLE{Belle:2019rba,
	AUTHOR=	"Caria, G. and others",
	COLLABORATION=	"Belle",
	TITLE=	"{Measurement of $\mathcal{R}(D)$ and $\mathcal{R}(D^*)$ with a semileptonic tagging method}",
	EPRINT=	"1910.05864",
	ARCHIVEPREFIX=	"arXiv",
	PRIMARYCLASS=	"hep-ex",
	REPORTNUMBER=	"Belle-2019-18, KEK-2019-40",
	DOI=	"10.1103/PhysRevLett.124.161803",
	JOURNAL=	"Phys. Rev. Lett.",
	VOLUME=	"124",
	PAGES=	"161803",
	YEAR=	"2020",
}

@ARTICLE{belle:2025,
	TITLE=	"Test of lepton flavor universality with measurements of {$R({D}^{+})$} and {$R({D}^{*+})$} using semileptonic {$B$} tagging at the {Belle II} experiment",
	AUTHOR=	"Adachi, I. and others",
	COLLABORATION=	"Belle II",
	JOURNAL=	"Phys. Rev. D",
	VOLUME=	"112",
	PAGES=	"032010",
	NUMPAGES=	"23",
	YEAR=	"2025",
	PUBLISHER=	"American Physical Society",
	DOI=	"10.1103/fmn3-h8fy",
	EPRINT=	"2504.11220",
	ARCHIVEPREFIX=	"arXiv",
	PRIMARYCLASS=	"hep-ex",
}

@ARTICLE{LHCb:2015gmp,
	AUTHOR=	"{LHCb Collaboration}",
	TITLE=	"{Measurement of the ratio of branching fractions $\mathcal{B}(\bar{ B}^0 \to D^{*+}\tau^{-}\bar{\nu}_{\tau})/\mathcal{B}(\bar{B}^0 \to D^{*+}\mu^{-}\bar{\nu}_{\mu})$}",
	EPRINT=	"1506.08614",
	ARCHIVEPREFIX=	"arXiv",
	PRIMARYCLASS=	"hep-ex",
	REPORTNUMBER=	"CERN-PH-EP-2015-150, LHCB-PAPER-2015-025",
	DOI=	"10.1103/PhysRevLett.115.111803",
	JOURNAL=	"Phys. Rev. Lett.",
	VOLUME=	"115",
	PAGES=	"111803",
	YEAR=	"2015",
	NOTE=	"[Erratum: \DOI{10.1103/PhysRevLett.115.159901}]",
}

@ARTICLE{LHCb:2017smo,
	AUTHOR=	"{LHCb Collaboration}",
	TITLE=	"{Measurement of the ratio of the $B^0 \to D^{*-} \tau^+ \nu_{\tau}$ and $B^0 \to D^{*-} \mu^+ \nu_{\mu}$ branching fractions using three-prong $\tau$-lepton decays}",
	EPRINT=	"1708.08856",
	ARCHIVEPREFIX=	"arXiv",
	PRIMARYCLASS=	"hep-ex",
	REPORTNUMBER=	"LHCB-PAPER-2017-017, CERN-EP-2017-212",
	DOI=	"10.1103/PhysRevLett.120.171802",
	JOURNAL=	"Phys. Rev. Lett.",
	VOLUME=	"120",
	PAGES=	"171802",
	YEAR=	"2018",
}

@ARTICLE{LHCb:2017rln,
	AUTHOR=	"{LHCb Collaboration}",
	TITLE=	"{Test of lepton flavor universality by the measurement of the $B^0 \to D^{*-} \tau^+ \nu_{\tau}$ branching fraction using three-prong $ \tau$ decays}",
	EPRINT=	"1711.02505",
	ARCHIVEPREFIX=	"arXiv",
	PRIMARYCLASS=	"hep-ex",
	REPORTNUMBER=	"CERN-EP-2017-256, LHCB-PAPER-2017-027",
	DOI=	"10.1103/PhysRevD.97.072013",
	JOURNAL=	"Phys. Rev. D",
	VOLUME=	"97",
	PAGES=	"072013",
	YEAR=	"2018",
}

@ARTICLE{LHCb:2017vlu,
	AUTHOR=	"{LHCb Collaboration}",
	TITLE=	"{Measurement of the ratio of branching fractions $\mathcal{B}(B_c^+ \,\to\,J/\psi\tau^+\nu_\tau)$/$\mathcal{B}(B_c^+\,\to\,J/\psi\mu^+ \nu_\mu)$}",
	EPRINT=	"1711.05623",
	ARCHIVEPREFIX=	"arXiv",
	PRIMARYCLASS=	"hep-ex",
	REPORTNUMBER=	"LHCB-PAPER-2017-035, CERN-EP-2017-275",
	DOI=	"10.1103/PhysRevLett.120.121801",
	JOURNAL=	"Phys. Rev. Lett.",
	VOLUME=	"120",
	PAGES=	"121801",
	YEAR=	"2018",
}

@ARTICLE{LHCb:2023cjr,
	AUTHOR=	"{LHCb Collaboration}",
	TITLE=	"{Test of lepton flavor universality using $B^0 \to D^{*-}\tau^+\nu_ {\tau}$ decays with hadronic $\tau$ channels}",
	EPRINT=	"2305.01463",
	ARCHIVEPREFIX=	"arXiv",
	PRIMARYCLASS=	"hep-ex",
	REPORTNUMBER=	"LHCb-PAPER-2022-052, CERN-EP-2023-062",
	DOI=	"10.1103/PhysRevD.108.012018",
	JOURNAL=	"Phys. Rev. D",
	VOLUME=	"108",
	PAGES=	"012018",
	YEAR=	"2023",
}

@ARTICLE{LHCb:2023zxo,
	AUTHOR=	"{LHCb Collaboration}",
	TITLE=	"{Measurement of the ratios of branching fractions $\mathcal{R}(D^{* })$ and $\mathcal{R}(D^{0})$}",
	EPRINT=	"2302.02886",
	ARCHIVEPREFIX=	"arXiv",
	PRIMARYCLASS=	"hep-ex",
	REPORTNUMBER=	"LHCb-PAPER-2022-039, CERN-EP-2022-284",
	DOI=	"10.1103/PhysRevLett.131.111802",
	JOURNAL=	"Phys. Rev. Lett.",
	VOLUME=	"131",
	PAGES=	"111802",
	YEAR=	"2023",
}

@ARTICLE{Barbier:2004ez,
	AUTHOR=	"R. Barbier and C. {B{\'e}rat} and M. {Besan{\c{c}}on} and M. Chemtob and A. Deandrea and E. Dudas and P. Fayet and S. Lavignac and G. Moreau and E. Perez and Y. Sirois",
	TITLE=	"{$R$}-parity-violating supersymmetry",
	JOURNAL=	"Phys. Rept.",
	VOLUME=	"420",
	YEAR=	"2005",
	PAGES=	"1",
	DOI=	"10.1016/j.physrep.2005.08.006",
	EPRINT=	"hep-ph/0406039",
	ARCHIVEPREFIX=	"arXiv",
	PRIMARYCLASS=	"hep-ph",
	SLACCITATION=	"%%CITATION = HEP-PH/0406039;%%",
}

@ARTICLE{Buonocore:2020erb,
	AUTHOR=	"Buonocore, Luca and Haisch, Ulrich and Nason, Paolo and Tramontano, Francesco and Zanderighi, Giulia",
	TITLE=	"Lepton-quark collisions at the {Large Hadron Collider}",
	EPRINT=	"2005.06475",
	ARCHIVEPREFIX=	"arXiv",
	PRIMARYCLASS=	"hep-ph",
	REPORTNUMBER=	"MPP-2020-69, ZU-TH 14/20",
	DOI=	"10.1103/PhysRevLett.125.231804",
	JOURNAL=	"Phys. Rev. Lett.",
	VOLUME=	"125",
	PAGES=	"231804",
	YEAR=	"2020",
}

@ARTICLE{lqToolbox,
	AUTHOR=	"Dor{\v s}ner, Ilja and Greljo, Admir",
	TITLE=	"{Leptoquark toolbox for precision collider studies}",
	EPRINT=	"1801.07641",
	ARCHIVEPREFIX=	"arXiv",
	PRIMARYCLASS=	"hep-ph",
	REPORTNUMBER=	"MITP-18-005",
	DOI=	"10.1007/JHEP05(2018)126",
	JOURNAL=	"JHEP",
	VOLUME=	"05",
	PAGES=	"126",
	YEAR=	"2018",
}

@ARTICLE{Blumlein,
	AUTHOR=	"Bl{\"u}mlein, Johannes and Boos, Edward and Kryukov, Alexander",
	TITLE=	"{Leptoquark pair production in hadronic interactions}",
	EPRINT=	"hep-ph/9610408",
	ARCHIVEPREFIX=	"arXiv",
	REPORTNUMBER=	"DESY-96-174, DESY-96--174",
	DOI=	"10.1007/s002880050538",
	JOURNAL=	"Z. Phys. C",
	VOLUME=	"76",
	PAGES=	"137",
	YEAR=	"1997",
}

@ARTICLE{OPAL:2003jow,
	AUTHOR=	"Abbiendi, G. and others",
	COLLABORATION=	"OPAL",
	TITLE=	"{Search for pair produced leptoquarks in $e^{+} e^{-}$ interactions at $\sqrt{s} \simeq$ 189--209 GeV}",
	EPRINT=	"hep-ex/0305053",
	ARCHIVEPREFIX=	"arXiv",
	REPORTNUMBER=	"CERN-EP-2003-021",
	DOI=	"10.1140/epjc/s2003-01325-y",
	JOURNAL=	"Eur. Phys. J. C",
	VOLUME=	"31",
	PAGES=	"281",
	YEAR=	"2003",
}

@ARTICLE{Chekanov:2003af,
	AUTHOR=	"Chekanov, S. and others",
	TITLE=	"Search for resonance decays to lepton+jet at {DESY HERA} and limits on leptoquarks",
	COLLABORATION=	"ZEUS",
	JOURNAL=	"Phys. Rev. D",
	VOLUME=	"68",
	YEAR=	"2003",
	PAGES=	"052004",
	DOI=	"10.1103/PhysRevD.68.052004",
	EPRINT=	"hep-ex/0304008",
	ARCHIVEPREFIX=	"arXiv",
	PRIMARYCLASS=	"hep-ex",
	REPORTNUMBER=	"DESY-03-041",
	SLACCITATION=	"%%CITATION = HEP-EX/0304008;%%",
}

@ARTICLE{H1Collaboration:2011qaa,
	AUTHOR=	"Aaron, F. D. and others",
	TITLE=	"Search for first generation leptoquarks in {$\Pe\Pp$} collisions at {HERA}",
	COLLABORATION=	"H1",
	JOURNAL=	"Phys. Lett. B",
	VOLUME=	"704",
	YEAR=	"2011",
	PAGES=	"388",
	DOI=	"10.1016/j.physletb.2011.09.017",
	EPRINT=	"1107.3716",
	ARCHIVEPREFIX=	"arXiv",
	PRIMARYCLASS=	"hep-ex",
	REPORTNUMBER=	"DESY-11-123",
	SLACCITATION=	"%%CITATION = ARXIV:1107.3716;%%",
}

@ARTICLE{Acosta:2005ge,
	AUTHOR=	"Acosta, D. and others",
	TITLE=	"Search for first-generation scalar leptoquarks in {$\Pp\Pap$} collisions at {$\sqrt{s} = 1.96$ TeV}",
	COLLABORATION=	"CDF",
	JOURNAL=	"Phys. Rev. D",
	VOLUME=	"72",
	YEAR=	"2005",
	PAGES=	"051107",
	DOI=	"10.1103/PhysRevD.72.051107",
	EPRINT=	"hep-ex/0506074",
	ARCHIVEPREFIX=	"arXiv",
	PRIMARYCLASS=	"hep-ex",
	REPORTNUMBER=	"FERMILAB-PUB-05-254-E",
	SLACCITATION=	"%%CITATION = HEP-EX/0506074;%%",
}

@ARTICLE{Abazov:2009ab,
	AUTHOR=	"Abazov, V. M. and others",
	TITLE=	"Search for pair production of first-generation leptoquarks in {$\Pp \Pap$} collisions at {$\sqrt{s} = 1.96$ TeV}",
	COLLABORATION=	"D0",
	JOURNAL=	"Phys. Lett. B",
	VOLUME=	"681",
	YEAR=	"2009",
	PAGES=	"224",
	DOI=	"10.1016/j.physletb.2009.10.016",
	EPRINT=	"0907.1048",
	ARCHIVEPREFIX=	"arXiv",
	PRIMARYCLASS=	"hep-ex",
	REPORTNUMBER=	"FERMILAB-PUB-09-342-E",
	SLACCITATION=	"%%CITATION = ARXIV:0907.1048;%%",
}

@ARTICLE{CMS:2010chx,
	AUTHOR=	"{CMS Collaboration}",
	TITLE=	"{Search for pair production of first-generation scalar leptoquarks in pp collisions at $\sqrt{s}=7$ TeV}",
	EPRINT=	"1012.4031",
	ARCHIVEPREFIX=	"arXiv",
	PRIMARYCLASS=	"hep-ex",
	REPORTNUMBER=	"CERN-PH-EP-2010-052, CMS-EXO-10-005",
	DOI=	"10.1103/PhysRevLett.106.201802",
	JOURNAL=	"Phys. Rev. Lett.",
	VOLUME=	"106",
	PAGES=	"201802",
	YEAR=	"2011",
}

@ARTICLE{CMS:2011zfm,
	AUTHOR=	"{CMS Collaboration}",
	TITLE=	"{Search for first generation scalar leptoquarks in the e$\nu$jj channel in pp collisions at $\sqrt{s}=$ 7 TeV}",
	EPRINT=	"1105.5237",
	ARCHIVEPREFIX=	"arXiv",
	PRIMARYCLASS=	"hep-ex",
	REPORTNUMBER=	"CERN-PH-EP-2011-062, CMS-EXO-10-006",
	DOI=	"10.1016/j.physletb.2011.07.089",
	JOURNAL=	"Phys. Lett. B",
	VOLUME=	"703",
	PAGES=	"246",
	YEAR=	"2011",
}

@ARTICLE{CMS:2012iln,
	AUTHOR=	"{CMS Collaboration}",
	TITLE=	"{Search for pair production of first- and second-generation scalar leptoquarks in pp collisions at $\sqrt{s}= 7$ TeV}",
	EPRINT=	"1207.5406",
	ARCHIVEPREFIX=	"arXiv",
	PRIMARYCLASS=	"hep-ex",
	REPORTNUMBER=	"CMS-EXO-11-028, CERN-PH-EP-2012-193",
	DOI=	"10.1103/PhysRevD.86.052013",
	JOURNAL=	"Phys. Rev. D",
	VOLUME=	"86",
	PAGES=	"052013",
	YEAR=	"2012",
}

@ARTICLE{CMS:2015gua,
	AUTHOR=	"{CMS Collaboration}",
	TITLE=	"{Search for pair production of first and second generation leptoquarks in proton-proton collisions at $\sqrt{s}$ = 8 TeV}",
	EPRINT=	"1509.03744",
	ARCHIVEPREFIX=	"arXiv",
	PRIMARYCLASS=	"hep-ex",
	REPORTNUMBER=	"CMS-EXO-12-041, CERN-PH-EP-2015-197",
	DOI=	"10.1103/PhysRevD.93.032004",
	JOURNAL=	"Phys. Rev. D",
	VOLUME=	"93",
	PAGES=	"032004",
	YEAR=	"2016",
}

@ARTICLE{CMS:2018ncu,
	AUTHOR=	"{CMS Collaboration}",
	TITLE=	"{Search for pair production of first-generation scalar leptoquarks at $\sqrt{s} =$ 13 TeV}",
	EPRINT=	"1811.01197",
	ARCHIVEPREFIX=	"arXiv",
	PRIMARYCLASS=	"hep-ex",
	REPORTNUMBER=	"CMS-EXO-17-009, CERN-EP-2018-265",
	DOI=	"10.1103/PhysRevD.99.052002",
	JOURNAL=	"Phys. Rev. D",
	VOLUME=	"99",
	PAGES=	"052002",
	YEAR=	"2019",
}

@ARTICLE{CMS:2025iix,
	AUTHOR=	"{CMS Collaboration}",
	TITLE=	"{Search for $t$-channel scalar and vector leptoquark exchange in the high-mass dimuon and dielectron spectra in proton-proton collisions at $\sqrt{s}$ = 13 TeV}",
	EPRINT=	"2503.20023",
	ARCHIVEPREFIX=	"arXiv",
	PRIMARYCLASS=	"hep-ex",
	REPORTNUMBER=	"CMS-EXO-22-013, CERN-EP-2024-275",
	DOI=	"10.1007/JHEP12(2025)052",
	JOURNAL=	"JHEP",
	VOLUME=	"12",
	PAGES=	"052",
	YEAR=	"2025",
}

@ARTICLE{ATLAS:2011atv,
	AUTHOR=	"{ATLAS Collaboration}",
	TITLE=	"{Search for pair production of first or second generation leptoquarks in proton-proton collisions at $\sqrt{s}=7$ TeV using the ATLAS detector at the LHC}",
	EPRINT=	"1104.4481",
	ARCHIVEPREFIX=	"arXiv",
	PRIMARYCLASS=	"hep-ex",
	REPORTNUMBER=	"CERN-PH-EP-2011-050",
	DOI=	"10.1103/PhysRevD.83.112006",
	JOURNAL=	"Phys. Rev. D",
	VOLUME=	"83",
	PAGES=	"112006",
	YEAR=	"2011",
}

@ARTICLE{ATLAS:2011zhi,
	AUTHOR=	"{ATLAS Collaboration}",
	TITLE=	"{Search for first generation scalar leptoquarks in pp collisions at $\sqrt{s}=7$ TeV with the ATLAS detector}",
	EPRINT=	"1112.4828",
	ARCHIVEPREFIX=	"arXiv",
	PRIMARYCLASS=	"hep-ex",
	REPORTNUMBER=	"CERN-PH-EP-2011-202",
	DOI=	"10.1016/j.physletb.2012.02.004",
	JOURNAL=	"Phys. Lett. B",
	VOLUME=	"709",
	PAGES=	"158",
	YEAR=	"2012",
	NOTE=	"[Erratum: \DOI{10.1016/j.physletb.2012.03.023}]",
}

@ARTICLE{ATLAS:2015hsi,
	AUTHOR=	"{ATLAS Collaboration}",
	TITLE=	"{Searches for scalar leptoquarks in pp collisions at $\sqrt{s}$ = 8 TeV with the ATLAS detector}",
	EPRINT=	"1508.04735",
	ARCHIVEPREFIX=	"arXiv",
	PRIMARYCLASS=	"hep-ex",
	REPORTNUMBER=	"CERN-PH-EP-2015-179",
	DOI=	"10.1140/epjc/s10052-015-3823-9",
	JOURNAL=	"Eur. Phys. J. C",
	VOLUME=	"76",
	PAGES=	"5",
	YEAR=	"2016",
}

@ARTICLE{ATLAS:2016wab,
	AUTHOR=	"{ATLAS Collaboration}",
	TITLE=	"{Search for scalar leptoquarks in pp collisions at $\sqrt{s}$ = 13 TeV with the ATLAS experiment}",
	EPRINT=	"1605.06035",
	ARCHIVEPREFIX=	"arXiv",
	PRIMARYCLASS=	"hep-ex",
	REPORTNUMBER=	"CERN-EP-2016-074",
	DOI=	"10.1088/1367-2630/18/9/093016",
	JOURNAL=	"New J. Phys.",
	VOLUME=	"18",
	PAGES=	"093016",
	YEAR=	"2016",
}

@ARTICLE{ATLAS:2019ebv,
	AUTHOR=	"{ATLAS Collaboration}",
	TITLE=	"{Searches for scalar leptoquarks and differential cross-section measurements in dilepton-dijet events in proton-proton collisions at a centre-of-mass energy of $\sqrt{s}$ = 13 TeV with the ATLAS experiment}",
	EPRINT=	"1902.00377",
	ARCHIVEPREFIX=	"arXiv",
	PRIMARYCLASS=	"hep-ex",
	REPORTNUMBER=	"CERN-EP-2018-262",
	DOI=	"10.1140/epjc/s10052-019-7181-x",
	JOURNAL=	"Eur. Phys. J. C",
	VOLUME=	"79",
	PAGES=	"733",
	YEAR=	"2019",
}

@ARTICLE{ATLAS:2020dsk,
	AUTHOR=	"{ATLAS Collaboration}",
	TITLE=	"{Search for pairs of scalar leptoquarks decaying into quarks and electrons or muons in $ \sqrt{s} $ = 13 TeV pp collisions with the ATLAS detector}",
	EPRINT=	"2006.05872",
	ARCHIVEPREFIX=	"arXiv",
	PRIMARYCLASS=	"hep-ex",
	REPORTNUMBER=	"CERN-EP-2020-084",
	DOI=	"10.1007/JHEP10(2020)112",
	JOURNAL=	"JHEP",
	VOLUME=	"10",
	PAGES=	"112",
	YEAR=	"2020",
}

@ARTICLE{ATLAS:2025upm,
	AUTHOR=	"{ATLAS Collaboration}",
	TITLE=	"{Search for resonant leptoquark production via lepton-jet signatures in pp collisions at $ \sqrt{s}=13 $ TeV and $ \sqrt{s}=13.6 $ TeV with the ATLAS detector}",
	EPRINT=	"2507.03650",
	ARCHIVEPREFIX=	"arXiv",
	PRIMARYCLASS=	"hep-ex",
	REPORTNUMBER=	"CERN-EP-2025-142",
	DOI=	"10.1007/JHEP12(2025)180",
	JOURNAL=	"JHEP",
	VOLUME=	"12",
	PAGES=	"180",
	YEAR=	"2025",
}

@MISC{hepdata,
	HOWPUBLISHED=	"{HEPD}ata record for this analysis",
	DOI=	"10.17182/hepdata.169082",
	YEAR=	"2026",
}

@ARTICLE{Phase1Pixel,
	AUTHOR=	"Adam, W. and others",
	COLLABORATION=	"Tracker Group of the CMS",
	TITLE=	"The {CMS} {Phase-1} Pixel Detector Upgrade",
	EPRINT=	"2012.14304",
	ARCHIVEPREFIX=	"arXiv",
	PRIMARYCLASS=	"physics.ins-det",
	DOI=	"10.1088/1748-0221/16/02/P02027",
	JOURNAL=	"JINST",
	VOLUME=	"16",
	PAGES=	"P02027",
	YEAR=	"2021",
}

@ARTICLE{CMS:2008xjf,
	AUTHOR=	"{CMS Collaboration}",
	TITLE=	"The {CMS} experiment at the {CERN} {LHC}",
	DOI=	"10.1088/1748-0221/3/08/S08004",
	JOURNAL=	"JINST",
	VOLUME=	"3",
	PAGES=	"S08004",
	YEAR=	"2008",
}

@ARTICLE{CMS:2023gfb,
	AUTHOR=	"{CMS Collaboration}",
	TITLE=	"{Development of the CMS detector for the CERN LHC Run 3}",
	EPRINT=	"2309.05466",
	ARCHIVEPREFIX=	"arXiv",
	PRIMARYCLASS=	"physics.ins-det",
	REPORTNUMBER=	"CMS-PRF-21-001, CERN-EP-2023-136",
	DOI=	"10.1088/1748-0221/19/05/P05064",
	JOURNAL=	"JINST",
	VOLUME=	"19",
	PAGES=	"P05064",
	YEAR=	"2024",
}

@ARTICLE{CMS:2020cmk,
	AUTHOR=	"{CMS Collaboration}",
	TITLE=	"Performance of the {CMS} {Level-1} trigger in proton-proton collisions at $\sqrt{s} = 13$\,{TeV}",
	JOURNAL=	"JINST",
	VOLUME=	"15",
	PAGES=	"P10017",
	YEAR=	"2020",
	DOI=	"10.1088/1748-0221/15/10/P10017",
	EPRINT=	"2006.10165",
	ARCHIVEPREFIX=	"arXiv",
	PRIMARYCLASS=	"hep-ex",
	REPORTNUMBER=	"CMS-TRG-17-001, CERN-EP-2020-065",
}

@ARTICLE{CMS:2016ngn,
	AUTHOR=	"{CMS Collaboration}",
	TITLE=	"The {CMS} trigger system",
	JOURNAL=	"JINST",
	VOLUME=	"12",
	PAGES=	"P01020",
	DOI=	"10.1088/1748-0221/12/01/P01020",
	YEAR=	"2017",
	EPRINT=	"1609.02366",
	ARCHIVEPREFIX=	"arXiv",
	PRIMARYCLASS=	"physics.ins-det",
	REPORTNUMBER=	"CMS-TRG-12-001, CERN-EP-2016-160",
	SLACCITATION=	"%%CITATION = ARXIV:1609.02366;%%",
}

@ARTICLE{CMS:2024aqx,
	AUTHOR=	"{CMS Collaboration}",
	TITLE=	"Performance of the {CMS} high-level trigger during {LHC} {Run 2}",
	EPRINT=	"2410.17038",
	ARCHIVEPREFIX=	"arXiv",
	PRIMARYCLASS=	"physics.ins-det",
	REPORTNUMBER=	"CMS-TRG-19-001, CERN-EP-2024-259",
	DOI=	"10.1088/1748-0221/19/11/P11021",
	JOURNAL=	"JINST",
	VOLUME=	"19",
	PAGES=	"P11021",
	YEAR=	"2024",
}

@ARTICLE{LUM-17-003,
	AUTHOR=	"{CMS Collaboration}",
	TITLE=	"Precision luminosity measurement in proton-proton collisions at $ \sqrt{s}={13\TeV}$ in 2015 and 2016 at {CMS}",
	EPRINT=	"2104.01927",
	ARCHIVEPREFIX=	"arXiv",
	PRIMARYCLASS=	"hep-ex",
	DOI=	"10.1140/epjc/s10052-021-09538-2",
	JOURNAL=	"Eur. Phys. J. C",
	VOLUME=	"81",
	PAGES=	"800",
	YEAR=	"2021",
}

@UNPUBLISHED{LUM-20-001-arxiv,
	AUTHOR=	"{CMS Collaboration}",
	TITLE=	"{Precision luminosity measurement in proton-proton collisions at a center-of-mass energy of 13 TeV with the CMS detector at the Large Hadron Collider}",
	EPRINT=	"2606.26832",
	ARCHIVEPREFIX=	"arXiv",
	PRIMARYCLASS=	"hep-ex",
	REPORTNUMBER=	"CMS-LUM-20-001, CERN-EP-2026-134",
	YEAR=	"2026",
}

@ARTICLE{CMS:2020uim,
	AUTHOR=	"{CMS Collaboration}",
	TITLE=	"{Electron and photon reconstruction and identification with the CMS experiment at the CERN LHC}",
	EPRINT=	"2012.06888",
	ARCHIVEPREFIX=	"arXiv",
	PRIMARYCLASS=	"hep-ex",
	REPORTNUMBER=	"CMS-EGM-17-001, CERN-EP-2020-219",
	DOI=	"10.1088/1748-0221/16/05/P05014",
	JOURNAL=	"JINST",
	VOLUME=	"16",
	PAGES=	"P05014",
	YEAR=	"2021",
}

@ARTICLE{amcnlo,
	AUTHOR=	"Frixione, Stefano and Webber, Bryan R.",
	TITLE=	"{Matching NLO QCD computations and parton shower simulations}",
	JOURNAL=	"JHEP",
	VOLUME=	"06",
	YEAR=	"2002",
	PAGES=	"029",
	DOI=	"10.1088/1126-6708/2002/06/029",
	EPRINT=	"hep-ph/0204244",
	ARCHIVEPREFIX=	"arXiv",
	PRIMARYCLASS=	"hep-ph",
	REPORTNUMBER=	"CAVENDISH-HEP-02-01, LAPTH-905-02, GEF-TH-2-2002",
	SLACCITATION=	"%%CITATION = HEP-PH/0204244;%%",
}

@ARTICLE{MadGraph,
	AUTHOR=	"Alwall, J. and Frederix, R. and Frixione, S. and Hirschi, V. and Maltoni, F. and Mattelaer, O. and Shao, H.-S. and Stelzer, T. and Torrielli, P. and Zaro, M.",
	TITLE=	"The automated computation of tree-level and next-to-leading order differential cross sections, and their matching to parton shower simulations",
	JOURNAL=	"JHEP",
	VOLUME=	"07",
	PAGES=	"079",
	YEAR=	"2014",
	DOI=	"10.1007/JHEP07(2014)079",
	EPRINT=	"1405.0301",
	ARCHIVEPREFIX=	"arXiv",
	PRIMARYCLASS=	"hep-ph",
}

@ARTICLE{nnpdf,
	AUTHOR=	"Ball, Richard D. and others",
	TITLE=	"{Parton distributions for the LHC Run II}",
	COLLABORATION=	"NNPDF",
	JOURNAL=	"JHEP",
	VOLUME=	"04",
	YEAR=	"2015",
	PAGES=	"040",
	DOI=	"10.1007/JHEP04(2015)040",
	EPRINT=	"1410.8849",
	ARCHIVEPREFIX=	"arXiv",
	PRIMARYCLASS=	"hep-ph",
	REPORTNUMBER=	"EDINBURGH-2014-15, IFUM-1034-FT, CERN-PH-TH-2013-253, OUTP-14-11P, CAVENDISH-HEP-14-11",
	SLACCITATION=	"%%CITATION = ARXIV:1410.8849;%%",
}

@ARTICLE{kramer,
	AUTHOR=	"Kr{\"a}mer, M. and Plehn, T. and Spira, M. and Zerwas, P. M.",
	TITLE=	"Pair production of scalar leptoquarks at the {CERN LHC}",
	JOURNAL=	"Phys. Rev. D",
	VOLUME=	"71",
	PAGES=	"057503",
	DOI=	"10.1103/PhysRevD.71.057503",
	YEAR=	"2005",
	EPRINT=	"hep-ph/0411038",
	ARCHIVEPREFIX=	"arXiv",
	PRIMARYCLASS=	"hep-ph",
	REPORTNUMBER=	"CERN-PH-TH-2004-207, DESY-04-200, EDINBURGH-2004-28, FERMILAB-PUB-04-298-T, PSI-PR-04-12",
	SLACCITATION=	"%%CITATION = HEP-PH/0411038;%%",
}

@ARTICLE{mandal,
	AUTHOR=	"Mandal, Tanumoy and Mitra, Subhadip and Seth, Satyajit",
	TITLE=	"{Pair production of scalar leptoquarks at the {LHC} to {NLO} parton shower accuracy}",
	EPRINT=	"1506.07369",
	ARCHIVEPREFIX=	"arXiv",
	PRIMARYCLASS=	"hep-ph",
	REPORTNUMBER=	"HRI-RECAPP-2015-013, MITP-15-043",
	DOI=	"10.1103/PhysRevD.93.035018",
	JOURNAL=	"Phys. Rev. D",
	VOLUME=	"93",
	PAGES=	"035018",
	YEAR=	"2016",
}

@ARTICLE{pdf4lhc,
	AUTHOR=	"Butterworth, Jon and others",
	TITLE=	"{PDF4LHC recommendations for LHC Run II}",
	EPRINT=	"1510.03865",
	ARCHIVEPREFIX=	"arXiv",
	PRIMARYCLASS=	"hep-ph",
	REPORTNUMBER=	"OUTP-15-17P, SMU-HEP-15-12, TIF-UNIMI-2015-14, LCTS-2015-27, CERN-PH-TH-2015-249",
	DOI=	"10.1088/0954-3899/43/2/023001",
	JOURNAL=	"J. Phys. G",
	VOLUME=	"43",
	PAGES=	"023001",
	YEAR=	"2016",
}

@ARTICLE{Frederix:2012ps,
	AUTHOR=	"Frederix, Rikkert and Frixione, Stefano",
	TITLE=	"{Merging meets matching in MC@NLO}",
	EPRINT=	"1209.6215",
	ARCHIVEPREFIX=	"arXiv",
	PRIMARYCLASS=	"hep-ph",
	REPORTNUMBER=	"CERN-PH-TH-2012-247, ZU-TH-21-12",
	DOI=	"10.1007/JHEP12(2012)061",
	JOURNAL=	"JHEP",
	VOLUME=	"12",
	PAGES=	"061",
	YEAR=	"2012",
}

@ARTICLE{Kallweit:2014xda,
	AUTHOR=	"Kallweit, Stefan and Lindert, Jonas M. and Maierhofer, Philipp and Pozzorini, Stefano and Schonherr, Marek",
	TITLE=	"{NLO} electroweak automation and precise predictions for {W+multijet} production at the {LHC}",
	EPRINT=	"1412.5157",
	ARCHIVEPREFIX=	"arXiv",
	PRIMARYCLASS=	"hep-ph",
	REPORTNUMBER=	"LPN14-127, IPPP-14-107, DCPT-14-214, MCNET-14-26, ZU-TH-42-14, MITP-14-102",
	DOI=	"10.1007/JHEP04(2015)012",
	JOURNAL=	"JHEP",
	VOLUME=	"04",
	PAGES=	"012",
	YEAR=	"2015",
}

@INPROCEEDINGS{Kallweit:2015fta,
	AUTHOR=	"Kallweit, Stefan and Lindert, Jonas M. and Pozzorini, Stefano and Schonherr, Marek and Maierhofer, Philipp",
	TITLE=	"{NLO} {QCD+EW} automation and precise predictions for {V+multijet} production",
	BOOKTITLE=	"{Proc. 50th Rencontres de Moriond on QCD and High Energy Interactions}",
	EPRINT=	"1505.05704",
	ARCHIVEPREFIX=	"arXiv",
	PRIMARYCLASS=	"hep-ph",
	REPORTNUMBER=	"DCPT-15-56, IPPP-15-28, MITP-15-037, ZU-TH-12-15",
	PAGES=	"121",
	YEAR=	"2015",
}

@ARTICLE{Kallweit:2015dum,
	AUTHOR=	"Kallweit, Stefan and Lindert, Jonas M. and Maierhofer, Philipp and Pozzorini, Stefano and Schonherr, Marek",
	TITLE=	"{NLO} {QCD+EW} predictions for {\PV + jets} including off-shell vector-boson decays and multijet merging",
	EPRINT=	"1511.08692",
	ARCHIVEPREFIX=	"arXiv",
	PRIMARYCLASS=	"hep-ph",
	REPORTNUMBER=	"DCPT-15-140, FR-PHENO-2015-014, IPPP-15-70, MCNET-15-23, ZU-TH-41-15, MITP-15-108",
	DOI=	"10.1007/JHEP04(2016)021",
	JOURNAL=	"JHEP",
	VOLUME=	"04",
	PAGES=	"021",
	YEAR=	"2016",
}

@ARTICLE{Lindert:2017olm,
	AUTHOR=	"Lindert, J. M. and others",
	TITLE=	"Precise predictions for {$\PV+$} jets dark matter backgrounds",
	EPRINT=	"1705.04664",
	ARCHIVEPREFIX=	"arXiv",
	PRIMARYCLASS=	"hep-ph",
	REPORTNUMBER=	"CERN-TH-2017-102, CERN-LPCC-2017-02, IPPP-17-38, FERMILAB-PUB-17-152-T, ZU--TH-12-17",
	DOI=	"10.1140/epjc/s10052-017-5389-1",
	JOURNAL=	"Eur. Phys. J. C",
	VOLUME=	"77",
	PAGES=	"829",
	YEAR=	"2017",
}

@ARTICLE{Alwall_2007,
	TITLE=	"Comparative study of various algorithms for the merging of parton showers and matrix elements in hadronic collisions",
	VOLUME=	"53",
	ISSN=	"1434-6052",
	DOI=	"10.1140/epjc/s10052-007-0490-5",
	JOURNAL=	"Eur. Phys. J. C",
	PUBLISHER=	"Springer Science and Business Media LLC",
	AUTHOR=	"Alwall, J. and H{\"o}che, S. and Krauss, F. and Lavesson, N. and L{\"o}nnblad, L. and Maltoni, F. and Mangano, M. L. and Moretti, M. and Papadopoulos, C. G. and Piccinini, F. and Schumann, S. and Treccani, M. and Winter, J. and Worek, M.",
	YEAR=	"2007",
	PAGES=	"473",
	ARCHIVEPREFIX=	"arXiv",
	EPRINT=	"0706.2569",
	PRIMARYCLASS=	"hep-ph",
}

@ARTICLE{Frixione:2007vw,
	AUTHOR=	"Frixione, Stefano and Nason, Paolo and Oleari, Carlo",
	TITLE=	"{Matching NLO QCD computations with parton shower simulations: The POWHEG method}",
	JOURNAL=	"JHEP",
	VOLUME=	"11",
	PAGES=	"070",
	DOI=	"10.1088/1126-6708/2007/11/070",
	YEAR=	"2007",
	EPRINT=	"0709.2092",
	ARCHIVEPREFIX=	"arXiv",
	PRIMARYCLASS=	"hep-ph",
	REPORTNUMBER=	"BICOCCA-FT-07-9, GEF-TH-21-2007",
	SLACCITATION=	"%%CITATION = ARXIV:0709.2092;%%",
}

@ARTICLE{powheg,
	AUTHOR=	"Alioli, Simone and Nason, Paolo and Oleari, Carlo and Re, Emanuele ",
	TITLE=	"{NLO vector-boson production matched with shower in POWHEG}",
	JOURNAL=	"JHEP",
	VOLUME=	"07",
	YEAR=	"2008",
	PAGES=	"060",
	DOI=	"10.1088/1126-6708/2008/07/060",
	EPRINT=	"0805.4802",
	ARCHIVEPREFIX=	"arXiv",
	PRIMARYCLASS=	"hep-ph",
	REPORTNUMBER=	"NSF-KITP-08-74",
	SLACCITATION=	"%%CITATION = ARXIV:0805.4802;%%",
}

@ARTICLE{Alioli:2009je,
	AUTHOR=	"Alioli, Simone and Nason, Paolo and Oleari, Carlo and Re, Emanuele ",
	TITLE=	"{NLO single-top production matched with shower in POWHEG: $s$- and $t$-channel contributions}",
	JOURNAL=	"JHEP",
	VOLUME=	"09",
	PAGES=	"111",
	DOI=	"10.1088/1126-6708/2009/09/111",
	NOTE=	"[Erratum: \DOI{10.1007/JHEP02(2010)011}]",
	YEAR=	"2009",
	EPRINT=	"0907.4076",
	ARCHIVEPREFIX=	"arXiv",
	PRIMARYCLASS=	"hep-ph",
	SLACCITATION=	"%%CITATION = ARXIV:0907.4076;%%",
}

@ARTICLE{Alioli:2010xd,
	AUTHOR=	"Alioli, Simone and Nason, Paolo and Oleari, Carlo and Re, Emanuele ",
	TITLE=	"{A general framework for implementing NLO calculations in shower Monte Carlo programs: The POWHEG BOX}",
	JOURNAL=	"JHEP",
	VOLUME=	"06",
	PAGES=	"043",
	DOI=	"10.1007/JHEP06(2010)043",
	YEAR=	"2010",
	EPRINT=	"1002.2581",
	ARCHIVEPREFIX=	"arXiv",
	PRIMARYCLASS=	"hep-ph",
	REPORTNUMBER=	"DESY-10-018, SFB-CPP-10-22, IPPP-10-11, DCPT-10-22",
	SLACCITATION=	"%%CITATION = ARXIV:1002.2581;%%",
}

@ARTICLE{Melia:2011tj,
	AUTHOR=	"Melia, Tom and Nason, Paolo and Rontsch, Raoul and Zanderighi, Giulia",
	TITLE=	"{{\PWp}{\PWm}, {\PW}{\PZ} and {\PZ}{\PZ} production in the POWHEG BOX}",
	EPRINT=	"1107.5051",
	ARCHIVEPREFIX=	"arXiv",
	PRIMARYCLASS=	"hep-ph",
	DOI=	"10.1007/JHEP11(2011)078",
	JOURNAL=	"JHEP",
	VOLUME=	"11",
	PAGES=	"078",
	YEAR=	"2011",
}

@ARTICLE{Nason:2013ydw,
	AUTHOR=	"Nason, Paolo and Zanderighi, Giulia",
	TITLE=	"{{\PWp}{\PWm}, {\PW}{\PZ} and {\PZ}{\PZ} production in the POWHEG-BOX-V2}",
	EPRINT=	"1311.1365",
	ARCHIVEPREFIX=	"arXiv",
	PRIMARYCLASS=	"hep-ph",
	DOI=	"10.1140/epjc/s10052-013-2702-5",
	JOURNAL=	"Eur. Phys. J. C",
	VOLUME=	"74",
	PAGES=	"2702",
	YEAR=	"2014",
}

@ARTICLE{Frixione:2007nw,
	AUTHOR=	"Frixione, Stefano and Nason, Paolo and Ridolfi, Giovanni",
	TITLE=	"{A Positive-weight next-to-leading-order Monte Carlo for heavy flavour hadroproduction}",
	EPRINT=	"0707.3088",
	ARCHIVEPREFIX=	"arXiv",
	PRIMARYCLASS=	"hep-ph",
	REPORTNUMBER=	"BICOCCA-FT-07-12, GEF-TH-19-2007",
	DOI=	"10.1088/1126-6708/2007/09/126",
	JOURNAL=	"JHEP",
	VOLUME=	"09",
	PAGES=	"126",
	YEAR=	"2007",
}

@ARTICLE{pythia8p2,
	AUTHOR=	"Sj{\"o}strand, Torbj{\"o}rn and Ask, Stefan and Christiansen, Jesper R. and Corke, Richard and Desai, Nishita and Ilten, Philip and Mrenna, Stephen and Prestel, Stefan and Rasmussen, Christine O. and Skands, Peter Z.",
	TITLE=	"{An Introduction to PYTHIA 8.2}",
	JOURNAL=	"Comput. Phys. Commun.",
	VOLUME=	"191",
	YEAR=	"2015",
	PAGES=	"159",
	DOI=	"10.1016/j.cpc.2015.01.024",
	EPRINT=	"1410.3012",
	ARCHIVEPREFIX=	"arXiv",
	PRIMARYCLASS=	"hep-ph",
	REPORTNUMBER=	"LU-TP-14-36, MCNET-14-22, CERN-PH-TH-2014-190, FERMILAB-PUB-14-316-CD, DESY-14-178, SLAC-PUB-16122",
	SLACCITATION=	"%%CITATION = ARXIV:1410.3012;%%",
}

@ARTICLE{Geant1,
	AUTHOR=	"Agostinelli, S. and others",
	COLLABORATION=	"GEANT4",
	TITLE=	"{{\GEANTfour}---A simulation toolkit}",
	JOURNAL=	"Nucl. Instrum. Meth. A",
	VOLUME=	"506",
	YEAR=	"2003",
	PAGES=	"250",
	DOI=	"10.1016/S0168-9002(03)01368-8",
	SLACCITATION=	"%%CITATION = NUIMA,A506,250;%%",
}

@ARTICLE{Geant2,
	AUTHOR=	"Allison, John and others",
	TITLE=	"{{\GEANTfour} developments and applications}",
	JOURNAL=	"IEEE Trans. Nucl. Sci.",
	VOLUME=	"53",
	YEAR=	"2006",
	PAGES=	"270",
	DOI=	"10.1109/TNS.2006.869826",
	SLACCITATION=	"%%CITATION = IETNA,53,270;%%",
}

@ARTICLE{cp5,
	AUTHOR=	"{CMS Collaboration}",
	TITLE=	"{Extraction and validation of a new set of CMS PYTHIA8 tunes from underlying-event measurements}",
	EPRINT=	"1903.12179",
	ARCHIVEPREFIX=	"arXiv",
	PRIMARYCLASS=	"hep-ex",
	REPORTNUMBER=	"CMS-GEN-17-001, CERN-EP-2019-007",
	DOI=	"10.1140/epjc/s10052-019-7499-4",
	JOURNAL=	"Eur. Phys. J. C",
	VOLUME=	"80",
	PAGES=	"4",
	YEAR=	"2020",
}

@ARTICLE{CMS:2016lmd,
	AUTHOR=	"{CMS Collaboration}",
	TITLE=	"{Jet energy scale and resolution in the CMS experiment in pp collisions at 8 TeV}",
	EPRINT=	"1607.03663",
	ARCHIVEPREFIX=	"arXiv",
	PRIMARYCLASS=	"hep-ex",
	REPORTNUMBER=	"CMS-JME-13-004, CERN-PH-EP-2015-305",
	DOI=	"10.1088/1748-0221/12/02/P02014",
	JOURNAL=	"JINST",
	VOLUME=	"12",
	PAGES=	"P02014",
	YEAR=	"2017",
}

@ARTICLE{CMS:2017yfk,
	AUTHOR=	"{CMS Collaboration}",
	TITLE=	"{Particle-flow reconstruction and global event description with the CMS detector}",
	EPRINT=	"1706.04965",
	ARCHIVEPREFIX=	"arXiv",
	PRIMARYCLASS=	"physics.ins-det",
	REPORTNUMBER=	"CMS-PRF-14-001, CERN-EP-2017-110",
	DOI=	"10.1088/1748-0221/12/10/P10003",
	JOURNAL=	"JINST",
	VOLUME=	"12",
	PAGES=	"P10003",
	YEAR=	"2017",
}

@TECHREPORT{CMS-TDR-15-02,
	AUTHOR=	"{CMS Collaboration}",
	TITLE=	"Technical proposal for the {Phase-II} upgrade of the {Compact Muon Solenoid}",
	URL=	"http://cds.cern.ch/record/2020886",
	TYPE=	"CMS Technical Proposal",
	NUMBER=	"CERN-LHCC-2015-010, CMS-TDR-15-02",
	YEAR=	"2015",
}

@ARTICLE{Cacciari:2008gp,
	AUTHOR=	"Cacciari, Matteo and Salam, Gavin P. and Soyez, Gregory",
	TITLE=	"The anti-\kt jet clustering algorithm",
	JOURNAL=	"JHEP",
	VOLUME=	"04",
	YEAR=	"2008",
	PAGES=	"063",
	DOI=	"10.1088/1126-6708/2008/04/063",
	EPRINT=	"0802.1189",
	ARCHIVEPREFIX=	"arXiv",
	PRIMARYCLASS=	"hep-ex",
}

@ARTICLE{Cacciari:2011ma,
	AUTHOR=	"Cacciari, Matteo and Salam, Gavin P. and Soyez, Gregory",
	TITLE=	"{FastJet} user manual",
	JOURNAL=	"Eur. Phys. J. C",
	VOLUME=	"72",
	PAGES=	"1896",
	DOI=	"10.1140/epjc/s10052-012-1896-2",
	YEAR=	"2012",
	EPRINT=	"1111.6097",
	ARCHIVEPREFIX=	"arXiv",
	PRIMARYCLASS=	"hep-ph",
	REPORTNUMBER=	"CERN-PH-TH-2011-297",
	SLACCITATION=	"%%CITATION = ARXIV:1111.6097;%%",
}

@ARTICLE{CMS:2019ctu,
	AUTHOR=	"{CMS Collaboration}",
	TITLE=	"{Performance of missing transverse momentum reconstruction in proton-proton collisions at $\sqrt{s} =$ 13 TeV using the CMS detector}",
	EPRINT=	"1903.06078",
	ARCHIVEPREFIX=	"arXiv",
	PRIMARYCLASS=	"hep-ex",
	REPORTNUMBER=	"CMS-JME-17-001, CERN-EP-2018-335",
	DOI=	"10.1088/1748-0221/14/07/P07004",
	JOURNAL=	"JINST",
	VOLUME=	"14",
	PAGES=	"P07004",
	YEAR=	"2019",
}

@ARTICLE{Sirunyan:2018fpa,
	AUTHOR=	"{CMS Collaboration}",
	TITLE=	"Performance of the {CMS} muon detector and muon reconstruction with proton-proton collisions at $\sqrt{s}=$ 13 {TeV}",
	JOURNAL=	"JINST",
	VOLUME=	"13",
	YEAR=	"2018",
	PAGES=	"P06015",
	DOI=	"10.1088/1748-0221/13/06/P06015",
	EPRINT=	"1804.04528",
	ARCHIVEPREFIX=	"arXiv",
	PRIMARYCLASS=	"physics.ins-det",
	REPORTNUMBER=	"CMS-MUO-16-001, CERN-EP-2018-058, CMS-MUO-16-001, CERN-EP-2018-058",
	SLACCITATION=	"%%CITATION = ARXIV:1804.04528;%%",
}

@ARTICLE{AsimovSignificance,
	AUTHOR=	"Cowan, Glen and Cranmer, Kyle and Gross, Eilam and Vitells, Ofer",
	TITLE=	"Asymptotic formulae for likelihood-based tests of new physics",
	JOURNAL=	"Eur. Phys. J. C",
	VOLUME=	"71",
	YEAR=	"2011",
	PAGES=	"1554",
	DOI=	"10.1140/epjc/s10052-011-1554-0",
	NOTE=	"[Erratum: \DOI{10.1140/epjc/s10052-013-2501-z}]",
	EPRINT=	"1007.1727",
	ARCHIVEPREFIX=	"arXiv",
	PRIMARYCLASS=	"physics.data-an",
	SLACCITATION=	"%%CITATION = ARXIV:1007.1727;%%",
}

@ARTICLE{deepjet,
	TITLE=	"{Jet flavour classification using \textsc{DeepJet}}",
	VOLUME=	"15",
	ISSN=	"1748",
	DOI=	"10.1088/1748-0221/15/12/P12012",
	JOURNAL=	"JINST",
	PUBLISHER=	"IOP Publishing",
	AUTHOR=	"Bols, E. and Kieseler, J. and Verzetti, M. and Stoye, M. and Stakia, A.",
	YEAR=	"2020",
	PAGES=	"P12012",
	EPRINT=	"2008.10519",
	ARCHIVEPREFIX=	"arXiv",
	PRIMARYCLASS=	"hep-ex",
}

@TECHREPORT{CMS-DP-2023-005,
	TITLE=	"{Performance summary of AK4 jet b tagging with data from proton-proton collisions at 13 TeV with the CMS detector}",
	AUTHOR=	"{CMS Collaboration}",
	YEAR=	"{2023}",
	URL=	"https://cds.cern.ch/record/2854609",
	NUMBER=	"CMS-DP-2023-005",
	TYPE=	"CMS Detector Performance Summary",
}

@ARTICLE{CMS:2017wtu,
	AUTHOR=	"{CMS Collaboration}",
	TITLE=	"{Identification of heavy-flavour jets with the CMS detector in pp collisions at 13 TeV}",
	EPRINT=	"1712.07158",
	ARCHIVEPREFIX=	"arXiv",
	PRIMARYCLASS=	"physics.ins-det",
	REPORTNUMBER=	"CMS-BTV-16-002, CERN-EP-2017-326",
	DOI=	"10.1088/1748-0221/13/05/P05011",
	JOURNAL=	"JINST",
	VOLUME=	"13",
	PAGES=	"P05011",
	YEAR=	"2018",
}

@ARTICLE{ZPrime2015,
	TITLE=	"Search for physics beyond the standard model in dilepton mass spectra in proton-proton collisions at $\sqrt{s}={8\TeV}$",
	VOLUME=	"04",
	PAGES=	"025",
	ISSN=	"1029-8479",
	DOI=	"10.1007/JHEP04(2015)025",
	JOURNAL=	"JHEP",
	PUBLISHER=	"Springer Science and Business Media LLC",
	AUTHOR=	"{CMS Collaboration}",
	YEAR=	"2015",
	EPRINT=	"1412.6302",
	ARCHIVEPREFIX=	"arXiv",
	PRIMARYCLASS=	"hep-ex",
}

@ARTICLE{Buckley:2014ana,
	AUTHOR=	"Buckley, Andy and Ferrando, James and Lloyd, Stephen and Nordstr{\"{o}}m, Karl and Page, Ben and R{\"{u}}fenacht, Martin and Sch{\"{o}}nherr, Marek and Watt, Graeme",
	TITLE=	"{LHAPDF6: parton density access in the LHC precision era}",
	JOURNAL=	"Eur. Phys. J. C",
	VOLUME=	"75",
	YEAR=	"2015",
	PAGES=	"132",
	DOI=	"10.1140/epjc/s10052-015-3318-8",
	EPRINT=	"1412.7420",
	ARCHIVEPREFIX=	"arXiv",
	PRIMARYCLASS=	"hep-ph",
	REPORTNUMBER=	"GLAS-PPE-2014-05, MCNET-14-29, IPPP-14-111, DCPT-14-222",
	SLACCITATION=	"%%CITATION = ARXIV:1412.7420;%%",
}

@ARTICLE{Sirunyan:2018nqx,
	AUTHOR=	"{CMS Collaboration}",
	TITLE=	"{Measurement of the inelastic proton-proton cross section at $\sqrt{s} =$ 13 TeV}",
	JOURNAL=	"JHEP",
	VOLUME=	"07",
	YEAR=	"2018",
	PAGES=	"161",
	DOI=	"10.1007/JHEP07(2018)161",
	EPRINT=	"1802.02613",
	ARCHIVEPREFIX=	"arXiv",
	PRIMARYCLASS=	"hep-ex",
	REPORTNUMBER=	"CMS-FSQ-15-005, CERN-EP-2018-004",
	SLACCITATION=	"%%CITATION = ARXIV:1802.02613;%%",
}

@ARTICLE{CLS1,
	AUTHOR=	"Junk, Thomas",
	TITLE=	"Confidence level computation for combining searches with small statistics",
	JOURNAL=	"Nucl. Instrum. Meth. A",
	VOLUME=	"434",
	YEAR=	"1999",
	PAGES=	"435",
	DOI=	"10.1016/S0168-9002(99)00498-2",
	EPRINT=	"hep-ex/9902006",
	ARCHIVEPREFIX=	"arXiv",
	PRIMARYCLASS=	"hep-ex",
	REPORTNUMBER=	"CARLETON-OPAL-PHYS-99-01, CERN-EP-99-041",
	SLACCITATION=	"%%CITATION = HEP-EX/9902006;%%",
}

@ARTICLE{CLS2,
	AUTHOR=	"Read, Alexander L.",
	TITLE=	"Presentation of search results: The {CL$_{\text{s}}$} technique",
	JOURNAL=	"J. Phys. G",
	VOLUME=	"28",
	YEAR=	"2002",
	PAGES=	"2693",
	DOI=	"10.1088/0954-3899/28/10/313",
	SLACCITATION=	"%%CITATION = JPAGA,G28,2693;%%",
}

@TECHREPORT{CMS-NOTE-2011-005,
	TITLE=	"Procedure for the {LHC} {Higgs} boson search combination in {Summer} 2011",
	AUTHOR=	"{ATLAS and CMS Collaborations, and LHC Higgs Combination Group}",
	NUMBER=	"CMS-NOTE-2011-005, ATL-PHYS-PUB-2011-011",
	YEAR=	"2011",
	REPORTNUMBER=	"CMS-NOTE-2011-005",
	URL=	"https://cds.cern.ch/record/1379837",
}

@ARTICLE{combinePaper,
	TITLE=	"{The CMS Statistical Analysis and Combination Tool: Combine}",
	VOLUME=	"8",
	PAGES=	"19",
	ISSN=	"2510-2044",
	DOI=	"10.1007/s41781-024-00121-4",
	JOURNAL=	"Comput. Softw. Big Sci.",
	PUBLISHER=	"Springer Science and Business Media LLC",
	YEAR=	"2024",
	EPRINT=	"2404.06614",
	ARCHIVEPREFIX=	"arXiv",
	PRIMARYCLASS=	"physics.data-an",
	AUTHOR=	"{CMS Collaboration}",
}
\cleardoublepage \appendix\section{The CMS Collaboration \label{app:collab}}\begin{sloppypar}\hyphenpenalty=5000\widowpenalty=500\clubpenalty=5000\cmsinstitute{Yerevan Physics Institute, Yerevan, Armenia}
{\tolerance=6000
A.~Gevorgyan\cmsorcid{0000-0003-2751-9489}, A.~Hayrapetyan, V.~Makarenko\cmsorcid{0000-0002-8406-8605}, A.~Tumasyan\cmsAuthorMark{1}\cmsorcid{0009-0000-0684-6742}
\par}
\cmsinstitute{Marietta Blau Institute for Particle Physics, Vienna, Austria}
{\tolerance=6000
W.~Adam\cmsorcid{0000-0001-9099-4341}, L.~Benato\cmsorcid{0000-0001-5135-7489}, T.~Bergauer\cmsorcid{0000-0002-5786-0293}, M.~Dragicevic\cmsorcid{0000-0003-1967-6783}, S.~Gundacker\cmsorcid{0000-0003-2087-3266}, A.K.~Guven\cmsorcid{0009-0004-5670-5138}, P.S.~Hussain\cmsorcid{0000-0002-4825-5278}, M.~Jeitler\cmsAuthorMark{2}\cmsorcid{0000-0002-5141-9560}, N.~Krammer\cmsorcid{0000-0002-0548-0985}, A.~Li\cmsorcid{0000-0002-4547-116X}, D.~Liko\cmsorcid{0000-0002-3380-473X}, M.~Matthewman, A.~Pfeiffer\cmsorcid{0000-0001-5328-448X}, J.~Schieck\cmsAuthorMark{2}\cmsorcid{0000-0002-1058-8093}, R.~Sch\"{o}fbeck\cmsAuthorMark{2}\cmsorcid{0000-0002-2332-8784}, M.~Shooshtari\cmsorcid{0009-0004-8882-4887}, M.~Sonawane\cmsorcid{0000-0003-0510-7010}, N.~Van~Den~Bossche\cmsorcid{0000-0003-2973-4991}, W.~Waltenberger\cmsorcid{0000-0002-6215-7228}, C.E.~Wulz\cmsAuthorMark{2}\cmsorcid{0000-0001-9226-5812}
% ...
\par}
$^{1}$Also at Yerevan State University, Yerevan, Armenia\\
$^{2}$Also at Technische Universit\"{a}t Wien, Vienna, Austria\\
% ...
\end{sloppypar}
\end{document}